\documentclass[a4paper,11pt]{article}
\usepackage{jheppub} % for details on the use of the package, please
\usepackage{appendix}                     % see the JHEP-author-manual
\usepackage[T1]{fontenc} % if needed
\def\nn{\nonumber}
\usepackage{here}
\usepackage{slashed}
\newcommand{\tr}{\mathop{\rm Tr}}

\newcommand{\bea}{\begin{eqnarray}}
\newcommand{\eea}{\end{eqnarray}}

\newcommand{\mbra}[1] { \left\{ #1 \right\}}

\title{\boldmath The Yang-Mills Mass Gap and Violation of Non-Abelian Bianchi Identity}

\author[a,1]{Tsuneo Suzuki,\note{Corresponding author}}
\affiliation[a]{Kanazawa University, Kanazawa 920-1192, Japan} 
\emailAdd{suzuki04@staff.kanazawa-u.ac.jp}

\abstract{
 When the Yang Mills (YM) gauge field contains a line-like singularity of the Dirac type,  non-Abelian Bianchi identity is broken and the violation (VNABI) $J_{\mu}(x)$ is found to be equal to Abelian monopole currents $k_{\mu}(x)$ exactly satisfying Abelian conservation conditions. There arise  magnetic $(U(1)_m)^3$ kinematical symmetries in $SU(2)$ YM. When three kinds of the Abelian monopoles condense in the vacuum, $SU(2)$ color confinement and the finite mass gap is realized.
This note is to review compactly how the YM mass gap is explained on the basis of the works about VNABI Abelian monopoles obtained by the author and his collaborators.  The YM theory with VNABI Abelian monopoles can be regarded as an extended system similar to QED with Dirac monopoles. Extending the Zwanziger formalism, one can construct a dual Ginzburg-Landau model containing three Abelian monopoles ($SU(2)$). Solving two-types of equations with respect to full Green functions, one can show how the YM mass gap appears when the monopole condensation occurs.   In the lattice framework, there are various  interesting numerical results showing the existence of the finite mass gap.  Abelian and monopole dominances of the static potential are observed without any additional gauge fixing. It is possible to prove  the existence of the continuum limit with respect to VNABI Abelian monopoles in $SU(2)$ and $SU(3)$ when the block-spin renormalization group and additional smooth gauge fixings reducing lattice artifact monopoles are used. The monopole density 
 $\rho$ and the coupling constants $f_i \equiv F(i)$ of the infrared effective monopole action are originally a function of the lattice distance $a(\beta)$, the number of the blocking transformation $n$ and the lattice volume $V$, but they are found to show a clear scaling behavior, that is, 
$\rho(a(\beta),n,V)\to \rho(b=na(\beta))$ and $f_i(a(\beta),n,V)\to f_i(b=na(\beta))$. In $SU(2)$, $\rho(b)$ and $f_i(b)$ are independent of the additional gauge fixings adopted for suppressing lattice artifact monopoles. Energy-entropy arguments with respect to Abelian monopoles are found to work also in the YM theory when the monopole entropy is evaluated by means of the monopole-loop distribution data. Monopole condensation showing the entropy dominance is seen numerically in $SU(2)$ and $SU(3)$.        
}

\begin{document} 

\maketitle
\flushbottom

\section{Introduction}
\label{sec:1}
\par  The Yang-Mills (YM) existence and mass gap problem is one of the Millennium Problems~\cite{CMI:2000mp}. It asks for a mathematically rigorous construction of a nontrivial quantum Yang-Mills theory~\cite{YM:1954} in 4 dimensions with a positive mass gap, for every compact simple gauge group G. 

Until recently, there has been no interacting quantum field theory in 4 dimensions which is formulated in a mathematically rigorous way. In October 2026, an AI company OpenAI announced an AI-generated construction of four-dimensional pure quantum Yang-Mills theory~\cite{openAI:2026}. However, the existence of the positive mass gap is not solved yet. The problem is intimately related to color confinement problem in quantum chromodynamics (QCD)~\cite{QCD:1973}.
     
\par   In this note, the author studying the color confinement mechanism on the basis of the dual Meissner picture tries to explain the present status of the research, although it is not yet rigorous mathematically.   
      
\par    The Yang-Mills theory (YM)~\cite{YM:1954} is described by the following Lagrangian
\begin{eqnarray}
L(x)&=&\frac{1}{2}\tr G_{\mu\nu}^2(x) \label{YM}\\
G_{\mu\nu}(x)&=&\partial_{\mu}A_{\nu}(x)-\partial_{\nu}A_{\mu}(x)
+ig[A_{\mu}(x),A_{\nu}(x)],
\end{eqnarray}
where $A_{\mu}(x)=A_{\mu}^a(x)T^a$ and $T^a$ is a generator of the group. The gauge coupling constant $g$ is dimensionless in d=4 dimension and so there are no parameters with a mass dimension.  YM is scale invariant. How to generate the mass gap from such a scale invariant theory is the problem we have to solve. The gauge symmetry is expected not to be spontaneously broken. One has to find out a new mechanism producing the mass gap. 
    
\par  Already in early 1970s, ideas of color confinement utilizing the magnetic-flux squeezing in the usual superconductor were proposed.  Nambu~\cite{Nambu:1974} found that a pair of magnetic monopoles in the Nielsen-Olesen model~\cite{Nielsen:1973} are confined due to the flux-squeezing of the Meissner effect~\cite{Meissner:1933}.  However if we tried to apply the fact to the quark confinement literally, quarks should have a magnetic charge as well as an electric color charge. This is contradictory to the asymptotic freedom~\cite{Gross:1973} of QCD considering 
  the Dirac quantization condition  between electric and magnetic charges~\cite{Dirac:1931}. Then Mandelstam~\cite{Mandelstam:1974pi} and 't Hooft~\cite{tHooft:1975pu} proposed a dual picture of the Meissner effect as the quark confinement mechanism assuming that the topological magnetic excitation of a Higgs field condenses in the vacuum.  However this idea cannot be applied straightforwardly to QCD without a Higgs field.  The usual superconductor theory is described by a charged Higgs field representing a charged Cooper pair and an Abelian $U(1)$ gauge field. Hence the dual Meissner picture is naively expected to be described by an Abelian magnetically charged (monopole) field and an Abelian dual gauge field.  QCD is composed of color electric non-Abelian gauge fields and quark fields without a Higgs scalar field. \textbf{ How to derive an Abelian magnetic monopole and a dual gauge field from QCD is crucial if the dual Meissner picture is realized in nature.}

\section{Abelian projection approach}
\label{sec:2} 
\par  An exact approach to Abelian magnetic monopoles in QCD was made first by 't Hooft~\cite{tHooft:1981ht} who introduced a partial gauge fixing $V(x)$ of $SU(3)$ keeping  a maximal torus group $U(1)\times U(1)$ unbroken. This approach is called as Abelian projection. Let us explain the method by adopting $SU(2)$ for simplicity. 
\begin{enumerate}
  \item Consider a composite operator $\Phi(A_\mu)$ transforming as an adjoint operator.
  \item $\Phi(x)$ can be diagonalized by a gauge transformation:
 $\Phi'(x)=V(x)\Phi(x)V^{\dag}(x)=\lambda(x)\sigma_3$
\item There is a $U(1)$ ambiguity  with respect to $V(x)$ corresponding to the maximal torus group of $SU(2)$. Let us fix the form of $V(x)$, say, as $V(x)=\exp(ia_1\sigma_1+ia_2\sigma_2)$ and consider the transformation property of $V$ under an arbitrary $SU(2)$ matrix $W(x)$. Then $V(x)$ transforms as $V^W(x)=d(x)V(x)W^{\dag}(x)$ so that
$\Phi^{'W}=V^W(x)\Phi^W(V^{W})^\dag(x)=\lambda(x)\sigma_3$, 
where $d(x)=\exp(ia_3\sigma_3) \in U(1)$ keeps the form of $V^W$ similarly as done in $V(x)$. 
\item Then the gauge field transforms as 
\begin{eqnarray*}
A'_{\mu}&=&VA_\mu V^{\dag}-\frac{i}{g}\partial_\mu VV^{\dag}\\
&=&dA'_\mu d^{\dag}-\frac{i}{g}\partial_\mu dd^{\dag}.
\end{eqnarray*}
Only the diagonal component of $A'_\mu(x)$ transforms as a photon with respect to the remaining $U(1)$ and other components transform as a charged matter.  
\item Define $\hat{\phi}\equiv V^{\dag}\sigma_3V$ transforming as an adjoint operator and $a_\mu=\textrm{Tr}\hat{\phi}A_\mu$:
\begin{eqnarray*}
A'_{\mu}=VA_\mu V^{\dag}-\frac{i}{g}\partial_\mu VV^{\dag}
\to  A^{'3}_\mu=a_\mu-\frac{1}{g(1+\hat{\phi}^3)}\epsilon_{3ab}\hat{\phi}^a\partial_\mu\hat{\phi}^b.
\end{eqnarray*}
There is a line singularity corresponding to $\hat{\phi}^3(x)=-1$. Note
$\hat{\phi}^2=1$.    
\item Monopole appears at the point where the gauge fixing matrix $V(x)$ (and $\hat{\phi}$) is not defined, i.e., at the space-time points   corresponding to $\Phi(x)=0$. 
\begin{eqnarray*}
f_{\mu\nu}&\equiv&\partial_\mu A^{'3}_\nu-\partial_\nu A^{'3}_\mu
=\partial_\mu a_\nu-\partial_\nu a_\mu -\frac{1}{g}\epsilon_{abc}\hat{\phi}^a\partial_\mu\hat{\phi}^b\partial_\nu\hat{\phi}^c,\\
\partial_\nu{}^{*}f_{\mu\nu}&=&k_\mu=\frac{1}{2g}\epsilon_{\mu\nu\rho\sigma}\epsilon_{abc}\partial_{\nu}\hat{\phi}^a(\partial_{\rho}\hat{\phi}^b)(\partial_{\sigma}\hat{\phi}^c).
\end{eqnarray*}
The magnetic current $k_{\mu}(x)$ satisfies the conservation law $\partial_{\mu}k_{\mu}(x)=0$ kinematically~\cite{Arafune:1974uy}. It is possible to prove the Dirac quantization condition $gg_m=4\pi N$. This integer $N$ corresponds to the element of the homotopy group $\Pi_2(SU(2)/U(1)=S^2)=Z$.
\item 't~Hooft conjectured that the monopoles appeared here condense in the vacuum, so that confinement of electric color charges occurs. 
 \end{enumerate}

\par     The Abelian projection method is characterized by a choice of an adjoint operator $\Phi(A_{\mu}(x))$ as shown above.
There are in principle infinite ways of choosing $\Phi(A_{\mu}(x))$ out of the gauge field $A_\mu(x)$.   The most adopted in numerical simulations is the maximally Abelian gauge (MAG)~\cite{Kronfeld:1987ri,Kronfeld:1987vd} where the diagonal components of gauge fields become dominant. In $SU(2)$, MAG becomes $(\partial^{\mu} \mp  igA^{\mu3})A_{\mu}^{\pm}=0$ and $\partial^{\mu}A_{\mu}^3=0$~\cite{Suzuki:1983}.  
In MAG,  the adjoint operator is written as $\Phi(A_{\mu}(x))=V^{\dag}(x)\sigma_3 V(x)$, where $V(x)$ is MAG matrix maximizing the diagonal components of gauge fields. There are other methods trying to define $\Phi(A_{\mu}(x))$ indirectly from gauge fields such as Ref.~\cite{Kato:2014}. 
 
\par      The Abelian projection scenario has been studied extensively with the help of Monte-Carlo simulations in the framework of lattice QCD.  When paying attention to the diagonal components alone many interesting results suggesting the correctness of the Abelian dual Meissner effect picture are obtained especially in MAG. 

\par The 't Hooft Abelian projection method is very interesting but it has two serious shortcomings.  One is about how to do a partial gauge fixing. There are infinite ways of gauge fixing schemes. The Abelian monopoles appear at the point where the gauge fixing matrix is not well defined. Hence the Abelian monopoles derived here are inevitably dependent on the gauge choice. Quite different monopole distributions on lattice are seen in various gauge-fixing schemes and it seems improbable that they have the same continuum limit.
Actually, the monopoles in the Polyakov gauge where the Polyakov loop operator~\cite{Polyakov:1975} is diagonalized are found to  be always time-like in the framework of  the 't Hooft Abelian projection~\cite{Chernodub:1998,Jahn:1998,Chernodub:2004}.   
     The other is that the monopole condensation leads us to that only $U(1)\times U(1)$ invariant states appear in the physical state. However $U(1)\times U(1)$ invariance is different from $SU(3)$ invariance expected from color confinement. The number of physical states is different between $SU(3)$ singlets and $U(1)\times U(1)$ invariant states after an Abelian projection. In relation to this, the difference of the roles of diagonal and off-diagonal components of gluons in the Abelian projection scheme is unnatural, since there is no natural reason to discriminate 8 gluons.
   
\section{Violation of non-Abelian Bianchi identity (VNABI)}
\label{sec:3}    
In 2014 an interesting idea~\cite{Suzuki:2014wya,Suzuki:2017lco} was proposed in  deriving  Abelian monopoles rigorously from YM without performing any Abelian projection. Hence there is no artificial gauge dependence nor the difference between diagonal and off-diagonal gluons. It is based on an assumption that original gauge fields contain a line-like singularity of the Dirac type. Then non-Abelian Bianchi identity is broken and the violation (VNABI) is found to be equal to Abelian monopole currents exactly satisfying Abelian conservation conditions.  

\par   Define a covariant derivative operator $D_{\mu}=\partial_{\mu}-igA_{\mu}$. The Jacobi identities are expressed as 
\begin{eqnarray}
\epsilon_{\mu\nu\rho\sigma}[D_{\nu},[D_{\rho},D_{\sigma}]]=0. \label{eq-Jacobi}
\end{eqnarray}
By direct calculations, one gets
\begin{eqnarray*}
[D_{\rho},D_{\sigma}]&=&-ig(\partial_{\rho}A_{\sigma}-\partial_{\sigma}A_{\rho}-ig[A_{\rho},A_{\sigma}])+[\partial_{\rho},\partial_{\sigma}]\\
&=&-igG_{\rho\sigma}+[\partial_{\rho},\partial_{\sigma}],
\end{eqnarray*}
where the second commutator term of the partial derivative operators can not be discarded, since gauge fields are assumed to have a line singularity. Actually, it is the origin of the violation of the non-Abelian Bianchi identities (VNABI) as shown in the following. The non-Abelian Bianchi identities and the Abelian Bianchi identities are, respectively: $D_{\nu}G^{*}_{\mu\nu}=0$ and $\partial_{\nu}f^{*}_{\mu\nu}=0$.
The relation $[D_{\nu},G_{\rho\sigma}]=D_{\nu}G_{\rho\sigma}$ and the Jacobi identities (\ref{eq-Jacobi}) lead us to
\begin{eqnarray}
J_\mu&=&\frac{1}{2}\epsilon_{\mu\nu\rho\sigma}D_{\nu}G_{\rho\sigma}
=-\frac{i}{2g}\epsilon_{\mu\nu\rho\sigma}[D_{\nu},[\partial_{\rho}\partial_{\sigma}]]\nn\\
&=&\frac{1}{2}\epsilon_{\mu\nu\rho\sigma}[\partial_{\rho},\partial_{\sigma}]A_{\nu}
=\partial_{\nu}f^{*}_{\mu\nu}=k_\mu, \label{eq-JK}
\end{eqnarray}
where $f_{\mu\nu}$ is defined as $f_{\mu\nu}=\partial_{\mu}A_{\nu}-\partial_{\nu}A_{\mu}=(\partial_{\mu}A^a_{\nu}-\partial_{\nu}A^a_{\mu})\sigma^a/2$. Namely Eq.(\ref{eq-JK}) shows that the violation of the non-Abelian Bianchi identities is equivalent to an Abelian monopole corresponding to the violation of the Abelian Bianchi identities. Since $J_\mu$ has three-color components in $SU(2)$, the above $k_\mu$ is composed also of three-color components, i.e., $k_\mu=\sum_{a=1}^3 k_{\mu}^a\sigma^a/2$. 

\par   Since $f^{*}_{\mu\nu}$ is an antisymmetric tensor, the Abelian monopole current $k_{\mu}(x)$ and VNABI $J_{\mu}$ satisfy kinematically a conservation condition~\cite{Arafune:1974uy} 
\begin{eqnarray}
\partial_{\mu}k_{\mu}(x)=\partial_{\mu}J_{\mu}(x)=0.
\end{eqnarray}
Hence there exist  dual magnetic but kinematical symmetries $(U(1)_m)^3$ in $SU(2)$ YM.

\section{Color confinement caused by condensation of VNABI Abelian monopoles }
\label{sec:4}   
It is possible to prove that if the VNABI Abelian monopoles make condensation, non-Abelian color confinement is proved~\cite{Suzuki:2017lco,Suzuki:2009}. Consider for simplicity $SU(2)$ YM. There are $(U(1)_m)^3$ symmetries. Consider first $U(1)_m^3$. Then the monopole $k_{\mu}^3$ condenses in the vacuum. Then the Abelian dual Meissner effect due to the monopole condensation leads us to that only the neutral state $|H>$ under $U(1)_e^3$ among $U(1)$ subgroups of $SU(2)$ can exist in nature. That is, 
\begin{eqnarray*}
e^{i\alpha^3(x)X^3}|H>=|H>,
\end{eqnarray*}
where $X^i$ are  a generator of $SU(2)$.
It is not $SU(2)$ color singlet. But there are other two local symmetries $U(1)_m^1$ and $U(1)_m^2$. Condensation of VNABI Abelian monopoles says that all three $U(1)_m$ are broken spontaneously. Hence 
the physical states should be invariant under three $U(1)_e^a \ \ (a=1\sim 3)$.     
Hence the physical states should satisfy
\begin{eqnarray*}
\tilde{V}(x)|H>=|H>,
\end{eqnarray*}
where $\tilde{V}(x)\equiv \Pi_{i=1}^3e^{i\alpha^i(x)X^i}$ and the ordering of the product is arbitrary. Since $\tilde{V}(x)\tilde{V}^{\dag}(x)=1$ and $\textrm{Det}\tilde{V}(x)=1$ and so $\tilde{V}(x)\in SU(2)$. It is possible also to prove that spontaneous breaking of $(U(1)_m)^8$ leads us to $SU(3)$ color confinement~\cite{Suzuki:2024}.  
\section{A dual Ginzburg-Landau model (DGL) for VNABI Abelian monopoles} 
\label{sec:5}
Ginzburg-Landau theory~\cite{Ginzburg:1950} is known to play an important role in describing superconductivity caused by
condensation of an electric Cooper pair~\cite{Cooper:1956}. 
If color confinement of QCD is caused by Abelian magnetic monopole condensation, such a phenomenological model is expected to exist as a dual version.
Actually, it is possible to write the dual Ginzburg-Landau  model (DGL) representing the above color confinement picture based on the Abelian dual Meissner effect due to the Abelian magnetic monopoles~\cite{Suzuki:1988,Maedan:1989,Maedan:1990}
 in the framework of the Abelian projection scheme.  Let us 
 review important results obtained with respect to the dual Ginzburg-Landau model. 
\subsection{DGL in Abelian projection scheme}
\label{sec:5-1}
In case of $SU(2)$ YM,  it is written for the diagonal color component by the Lagrangian with the help of the dual vector field $C_{\mu}$ and a constant vector $n_{\mu}$~\cite{Suzuki:1988}:
\begin{eqnarray}
L&=&L_1 +L_2 +L_3+L_4 \label{DGL}\\
L_1&=&-\frac{1}{2n^2}[n\cdot(\partial\wedge A)]^2-\frac{1}{2n^2}[n\cdot(\partial\wedge A)]\cdot[n\cdot(\partial\wedge C)^*]\nn\\
&&+(A\to C, C\to -A), \label{DGL1}\\
L_2&=&k_{\mu}C^{\mu}\label{DGL2} \\
L_3&=&j_{\mu}^{(ext)}A^{\mu}\label{DGL3} \\
L_4&=& \textrm{interactions  with off-diagonal gluon components},\nn
\end{eqnarray}
where Zwanziger notation~\cite{Zwanziger:1971} is used: $(\partial\wedge A)=(\partial_\mu A_\nu-\partial_\nu A_\mu)=f_{\mu\nu}$ and
$(\partial\wedge C)^*_{\mu\nu}=1/2\epsilon_{\mu\nu\rho\sigma}
(\partial\wedge C)_{\rho\sigma}$. $j_{\mu}^{(ext)}$ 
is an electric external current which couples with $A^{\mu}$ linearly.
Following Bardacki-Samuel~\cite{Bardacki:1978}, one can sum up all possible monopole trajectories and get a new form of Lagrangian
$L'_2=|(\partial_\mu+ig_mC_\mu)\chi|^2$ in terms of the monopole scalar field $\chi$ instead of $L_2$. Here Abelian dominance is assumed, that is, Abelian components alone are assumed to play a key role in color confinement~\cite{Ezawa:1982}.
Then neglecting the other color components and integrating 
$A_\mu$ fields, the Lagrangian becomes
\begin{eqnarray}
L&=& -\frac{1}{4}H_{\mu\nu}^2 +|(\partial_\mu+ig_mC_\mu)\chi|^2 -\lambda(|\chi|^2-v^2),\label{DGL_SU2}\\
H_{\mu\nu}&=&\partial_\mu C_\nu-\partial_\nu C_\mu +\epsilon_{\mu\nu\lambda\sigma}\int d^4yn_{\lambda}(n\cdot\partial)^{-1}(x-y)j^{ext}_\sigma,
\end{eqnarray}
where monopole self-interactions leading to the monopole condensation is introduced. 

\par It is possible to extend the above to $SU(3)$~\cite{Maedan:1989}. Interesting results were obtained by solving the classical equations of motion of  DGL~\cite{Koma:2003gq}. Color-electric flux is shown to be squeezed due to the surrounding monopole solenoidal current. In the $SU(3)$ baryon case, the distributions of electric field, the scalar field and the energy are obtained by solving the classical equations~\cite{Kamizawa:1993}.

\subsection{DGL  for VNABI Abelian monopoles}
\label{sec:5-2}
Let us consider the dual Ginzburg-Landau model in the case of Abelian monopoles from VNABI.  When VNABI condenses in the vacuum, there appear 
kinematical $(U(1)_m)^3$ symmetries. Three dual gauge fields
$C^a_{\mu}(x)$ for $a=1\sim 3$ appear corresponding to $A^a_{\mu}(x)$. We get the Lagrangian as follows:
\begin{eqnarray}
\mathrm{L}&=&-\frac{1}{2n^2}\sum_{a=1}^3[n\cdot(\partial\wedge A^a)]^2-\frac{1}{2n^2}[n\cdot(\partial\wedge A^a)]\cdot[n\cdot(\partial\wedge C^a)^*]\nn\\
&&+(A\to C, C\to -A)  + \mathrm{L}^2+ \mathrm{L}^3\label{DGL-VNABI}\\
\mathrm{L}^2&=&\sum_{a=1}^3 k^a_{\mu}C^{a\mu}\label{L2}\\
\mathrm{L}^3&=&-\frac{1}{4}\sum_{a=1}^3 (G^a_{\mu\nu}-f^a_{\mu\nu})^2\label{L3}
\end{eqnarray}
where $F^a_{\mu\nu}$ and $f^a_{\mu\nu}$ are non-Abelian and Abelian field strengths, respectively. All three color components are treated equally corresponding to $(U(1)_m)^3$ symmetries. 

\subsection{YM mass-gap from DGL}
\label{sec:5-3} 
   It is interesting to see  from the above DGL  how the finite YM mass-gap appears on the assumption of the monopole condensation~\cite{Suzuki:1989}. Let us follow the old work~\cite{Suzuki:1989}. 
Quantize the system (\ref{DGL-VNABI}) canonically.  Consider one color component and omit the color index here. The equation of motion of $A_{\mu}$ is 
\begin{eqnarray}
&&\frac{1}{n^2}\left[(n\cdot\partial)^2A^{\mu}-(n\cdot\partial)n^{\mu}(n\cdot A)
-(n\cdot\partial)\partial^{\mu}(n\cdot A)+n^{\mu}\partial^2(n\cdot A)
-\epsilon^{\mu\alpha\beta\nu}(n\cdot\partial)n_{\alpha}\partial_{\beta}C_{\nu}\right]
\nn\\
 &=&j^{\mu}
\label{EQA}, 
\end{eqnarray}
where $j_{\mu}=\delta(\int d^4x\mathrm{L}^3)/\delta A^{\mu}$. 
A similar equation holds for $C_{\mu}$. All $A_{\mu}$ and $C_{\mu}$ fields are not independent and there are constraints~\cite{Dirac:1950}. Let us introduce new constant vectors $\vec{\tau}_i\ \ (i=1,2)$ such that $\vec{\tau}_1\times\vec{\tau}_2=\vec{n}$ ($n^0=0$ for simplicity). Define $V_{\mu}^{(i)}=(A_{\mu},C_{\mu})$ and canonical momenta of $V_{\mu}^{(i)}$ as $\pi^{\mu}_{i}$. There are four second-class constraints    
$\vec\tau_i\cdot(\vec{\pi}_j-(\epsilon(\vec{\nabla}\times\vec{V}^{(k)})/2)=0$ and four first-class constraints $\vec{\nabla}\cdot\vec{\pi}_(1)-j^0=\vec{\nabla}\cdot\vec{\pi}_(2)-k^0=\pi^0_{j}=0$~\cite{Blagojevic:1979}. Corresponding to the latter constraints, we adopt the following gauge conditions:
\begin{eqnarray*}
\vec{n}\cdot\vec{A}=\vec{n}\cdot\vec{C}=A^0=C^0=0.
\end{eqnarray*}
Using the constraints, it is possible to eliminate either $\vec{A}$ or $\vec{C}$ completely. 

\par Let us next derive propagators of the field $A_{\mu}$ and $C_{\mu}$. Write the Fourier transforms of $i^{-1}<0|T(V^{(i)\mu}(x)V^{(j)\nu}(y))|0>$ as $D^{\mu\nu}_F(i=j=1)$, $E^{\mu\nu}_F(i=j=2)$ and $Y^{\mu\nu}_F(i=1,j=2)$ respectively. To derive the free propagators is easy:
\begin{eqnarray*}
D^{\mu\nu}_F(k)=E^{\mu\nu}_F(k)=-\frac{1}{k^2}\omega^{\mu\nu}\ \ \mathrm{and} 
Y^{\mu\nu}_F(k)=-\frac{1}{k^2(n\cdot k)}\zeta^{\mu\nu},  
\end{eqnarray*}
where $\omega_{\mu\nu}=g_{\mu\nu}-(n\cdot k)^{-1}(n_{\mu}k_{\nu}+n_{\nu}k_{\mu})+n^2(n\cdot k)^{-2}k_{\mu}k_{\nu}$ and $\zeta_{\mu\nu}=\epsilon_{\mu\nu\rho\sigma}n^{\rho}k^{\sigma}$. $(n\cdot k)^{-1}$ is interpreted as the principal part.
\par Brandt et al.~\cite{Brand:1979} proved that the full Green functions of gauge-invariant operators
like the currents are $n_{\mu}$-independent to all orders. When  using the generating functional expressed in terms of the Hori operator~\cite{Hori:1952,Leschke:1978}, it is possible to derive the following integral equation with respect to the full propagator:
\begin{eqnarray}
&&\ll0|T(V_{\mu}^{H(i)}(x)V_{\nu}^{H(j)}(y)|0\gg =<0|T(V_{\mu}^{(i)}(x)V_{\nu}^{(j)}(y)|0>+\int d^4x'd^4y'\nn\\
&&<0|T(V_{\mu}^{(i)}(x)V_{\alpha}^{(a)}(x')|0><0|T(V_{\nu}^{(j)}(y)V_{\beta}^{(b)}(y')|0>L_{ab}^{\alpha\beta}(x'-y'),\label{Full-Prop}\\
&&L_{ab}^{\alpha\beta}(x'-y')\equiv \ll 0|T\left\{\frac{\delta L_{2+3}}{\delta V_{\alpha}^{H(a)}(x')}\frac{\delta L_{2+3}}{\delta V_{\beta}^{H(b)}(y')}-\frac{i\delta^2L_{2+3}}{\delta V_{\alpha}^{H(a)}(x')\delta V_{\beta}^{H(b)}(y')} \right\}|0\gg \label{Lab},
\end{eqnarray}
where $L_{2+3}\equiv \int d^4z(\mathrm{L}^2+\mathrm{L}^3)$, $V_{\mu}^{H(i)}$ stands for the Heisenberg field of $V_{\mu}^{(i)}$ and the vacuum $|0\gg $ is the true vacuum.
The operators in the $T$-product of Eq.(\ref{Lab}) are all
gauge-invariant. Since $L_{ab}^{\alpha\beta}(x' - y')$ are the full Green functions, they are $n_{\mu}$ independent. The Fourier transforms of $L_{11}^{\alpha\beta}$ and $L_{22}^{\alpha\beta}$ are expressed as $i(g^{\alpha\beta}k^2-k^{\alpha}k^{\beta})C(k^2)$ and $i(g^{\alpha\beta}k^2-k^{\alpha}k^{\beta})D(k^2)$, respectively. $L_{12}^{\alpha\beta}$ and $L_{21}^{\alpha\beta}$ vanish since it is
impossible to write them in an $n_{\mu}$ independent way. Solving Eq.(\ref{Full-Prop}), the full propagators in terms of $C(k^2)$ and $D(k^2)$ are
\begin{eqnarray}
D_{F}^{'\mu\nu}(k)&=& -\frac{1}{k^2}(1+C+D)\omega^{\mu\nu}+\frac{n^2}{(n\cdot k)^2}D\lambda^{\mu\nu},\\
E_{F}^{'\mu\nu}(k)&=& -\frac{1}{k^2}(1+C+D)\omega^{\mu\nu}+\frac{n^2}{(n\cdot k)^2}C\lambda^{\mu\nu},\\
Y_{F}^{'\mu\nu}(k)&=&-\frac{1}{k^2(n\cdot k)}(1+C+D)\zeta^{\mu\nu}, 
\end{eqnarray}
where $\lambda_{\mu\nu}=g_{\mu\nu}-(n^2)^{-1}n_{\mu}n_{\nu}$. Here $(n\cdot k)^{-2}$ is interpreted as $[(n\cdot k+i\epsilon)^{-2}+(n\cdot k-i\epsilon)^{-2}]$\cite{Maedan:1989}.

\par It is possible on the other hand, to express the full propagators in terms of the proper functions which are $n_{\mu}$ dependent in general. Let us express the proper functions of $(A_{\mu}A_{\nu})$, $(C_{\mu}C_{\nu})$ and $(A_{\mu}C_{\nu})=-(C_{\mu}A_{\nu})$ as $i\Xi_{\mu\nu}$, $i\Sigma_{\mu\nu}$ and $i\Omega_{\mu\nu}$. Then four equations appear:
\begin{eqnarray}
D_{F}^{'\mu\nu}&=&D_{F}^{\mu\nu}-(D_{F}^{\mu\alpha}\Xi_{\alpha\beta}-Y_{F}^{\mu\alpha}\Omega_{\alpha\beta})D_{F}^{'\beta\nu}+(Y_{F}^{\mu\alpha}\Sigma_{\alpha\beta}+D_{F}^{\mu\alpha}\Omega_{\alpha\beta})Y_{F}^{'\beta\nu}\label{PF1}\\
Y_{F}^{'\mu\nu}&=&Y_{F}^{\mu\nu}-(D_{F}^{\mu\alpha}\Xi_{\alpha\beta}-Y_{F}^{\mu\alpha}\Omega_{\alpha\beta})Y_{F}^{'\beta\nu}-(Y_{F}^{\mu\alpha}\Sigma_{\alpha\beta}+D_{F}^{\mu\alpha}\Omega_{\alpha\beta})E_{F}^{'\beta\nu}\label{PF2}\\
Y_{F}^{'\mu\nu}&=&Y_{F}^{\mu\nu}-(E_{F}^{\mu\alpha}\Sigma_{\alpha\beta}-Y_{F}^{\mu\alpha}\Omega_{\alpha\beta})Y_{F}^{'\beta\nu}-(Y_{F}^{\mu\alpha}\Xi_{\alpha\beta}+E_{F}^{\mu\alpha}\Omega_{\alpha\beta})D_{F}^{'\beta\nu}\label{PF3}\\
E_{F}^{'\mu\nu}&=&E_{F}^{\mu\nu}-(E_{F}^{\mu\alpha}\Sigma_{\alpha\beta}-Y_{F}^{\mu\alpha}\Omega_{\alpha\beta})E_{F}^{'\beta\nu}+(Y_{F}^{\mu\alpha}\Xi_{\alpha\beta}+E_{F}^{\mu\alpha}\Omega_{\alpha\beta})Y_{F}^{'\beta\nu}\label{PF4}.
\end{eqnarray}
$\Xi_{\mu\nu}$ and $\Sigma_{\mu\nu}$ are symmetric tensors. There are four symmetric tensors $g_{\mu\nu}$, $k_{\mu}k_{\nu}$, $(n_{\mu}k_{\nu}+n_{\nu}k_{\mu})$ and $n_{\mu}n_{\nu}$. But all propagators are orthogonal to $n_{\mu}$ and so the last two do not contribute. $\Xi_{\mu\nu}$ and $\Sigma_{\mu\nu}$ are defined as $\Xi_{\mu\nu}=\Xi_1(g_{\mu\nu}k^2-k_{\mu}k_{\nu})+\Xi_2 k_{\mu}k_{\nu}$ and  $\Sigma_{\mu\nu}=\Sigma_1(g_{\mu\nu}k^2-k_{\mu}k_{\nu})+\Sigma_2 k_{\mu}k_{\nu}$. $\Omega_{\mu\nu}$ is antisymmetric and so is written as $\Omega\epsilon_{\mu\nu\lambda\sigma}n^{\lambda}k^{\sigma}$. $X_i$, $\Sigma_i$ and $\Omega$ are functions of $k^2$ and $(n\cdot k)$. 
\par Equations (\ref{PF1})$\sim$ (\ref{PF4}) can be solved. When we compare the two expressions of the full propagators, all proper functions are written in terms of $C(k^2)$ and $D(k^2)$. We get the two important equations: 
\begin{eqnarray}
\Xi_1&=&\frac{C(1+D)(n\cdot k)^2}{(1+C+D)(n\cdot k)^2+CDn^2k^2}\label{Xi}\\
\Sigma_1&=&\frac{D(1+C)(n\cdot k)^2}{(1+C+D)(n\cdot k)^2+CDn^2k^2}.
\end{eqnarray}
The $n_{\mu}$ dependence are determined in $\Xi_1$ and $\Sigma_1$.

\par Let us here assume that the monopole condensation occurs in the infrared region of QCD. The monopole condensation means a spontaneous breaking of the magnetic $U(1)_m$ symmetry. Then the (dual) Higgs mechanism works. The proper function $\Sigma_1(k^2,n\cdot k)$ has a massless pole:
\begin{eqnarray}
\Sigma_1(k^2,n\cdot k)=\frac{m^2}{k^2}+\ldots ,\label{Sigma} 
\end{eqnarray}
where $m^2$ is a mass parameter. Since $C(k^2)$ and $D(k^2)$ are functions of $k^2$ alone,  the behavior (\ref{Sigma}) is realized when $D(k^2)=m^2(k^2-m^2)^{-1}+O((k^2)^2)$ and $C(k^2)=O((k^2)^2)$ around $k^2\sim 0$. The behaviors of the full propagators are fixed to be 
\begin{eqnarray}
D_{F}^{'\mu\nu}(k)&=&-\frac{1}{k^2-m^2}\omega^{\mu\nu}+\frac{n^2}{(n\cdot k)^2}\frac{m^2}{k^2-m^2}\lambda^{\mu\nu}+O\left(k^2,\frac{(k^2)^2}{(n\cdot k)^2}\right),\\
E_{F}^{'\mu\nu}(k)&=&-\frac{1}{k^2-m^2}\omega^{\mu\nu}+O\left(k^2,\frac{(k^2)^2}{(n\cdot k)^2}\right),\\
Y_{F}^{'\mu\nu}(k)&=&-\frac{1}{(n\cdot k)}\frac{1}{k^2-m^2}\zeta^{\mu\nu}+ 
O\left(\frac{k^3}{(n\cdot k)}\right).
\end{eqnarray}
We see that the massless poles disappear. After integrating out $C_{\mu}$ field in the presence of the spontaneously generated mass, there appear a new term added to the free Lagrangian of $A_{\mu}$:
\begin{eqnarray*}
L_0=\frac{1}{2}A_{\mu}(g^{\mu\nu}-\partial^{\mu}\partial^{\nu})A_{\nu}+
\frac{1}{2}A_{\mu}X^{\mu\nu}A_{\nu},
\end{eqnarray*}
where $X_{\mu\nu}=m^2[(n\cdot\partial)^2+n^2m^2]^{-1}\epsilon_{\alpha\beta\gamma\mu}\epsilon^\alpha_{\delta\eta\nu}n^{\beta}n^{\delta}\partial^{\gamma}\partial^{\eta}$. Although the electric $U(1)_e$ is not broken, the mass dependent term appears. But it does not produce a simple mass pole to the $A_{\mu}$ propagator. 
\par The system has a $U(1)_e\times U(1)_m$ symmetry. There are in principle, four phases. The Coulomb phase is that both $U(1)$ are not broken. When $U(1)_e$ alone is broken, it is the Higgs phase. The dual is the confinement phase. {\bf It is interesting to see from Eq.(\ref{Xi}) and Eq.(\ref{Sigma}) that the case in which both $U(1)$ are broken spontaneously is not realized~\cite{Suzuki:1989}}.

\section{Lattice formulation of VNABI Abelian monopoles}
\label{sec:6}
To prove the YM mass gap problem from the dual Meissner effect coming from Abelian monopole condensation, we have to formulate the YM theory in a mathematically rigorous way. One method is to formulate YM on 4 dimensional lattice with a finite volume $V$ and a finite lattice distance $a(\beta)$ depending on the coupling constant $\beta$ and then study both the infinite volume $V\to\infty$  and the continuum $a(\beta)\to 0$ limits to get physical results~\cite{Wilson:1974}.  Consider $SU(2)$ YM theory for simplicity. The $SU(2)$ YM gauge field is described by a link field $U(s,\mu)$ as a group element  and the action is composed of a gauge field action $S_G(U)$  written by an $SU(2)$ invariant function  of $U(s,\mu)$. The simplest gauge action is the Wilson action:
\begin{eqnarray*}
S_{G}(U) &=& \beta \sum\limits_{s, \mu<\nu}(1~-~\frac{1}{3}\text{Re}\text{Tr}U_{\mu\nu}(s)),
\end{eqnarray*}
where $\beta=6/g^2$ and $U_{\mu\nu}(s) = U(s,\mu) U(s+\hat{\mu},\nu)U^\dagger(s+\hat{\nu},\mu) U^\dagger(s,\nu) $.
 
\subsection{Extraction of Abelian link fields from $U(s,\mu)$}
\label{sec:6-1}
To study the dual superconductor mechanism caused by VNABI Abelian monopoles on lattice, it is necessary to extract first an Abelian link gauge field $\theta_\mu^a(s)$ of color $a$ out of a non-Abelian link field $U(s,\mu)$. The method is not unique of course at a finite lattice distance.   
 The following method is applicable for VNABI Abelian monopoles as well as those in the Abelian projection in $SU(2)$~\cite{Kronfeld:1987ri,Kronfeld:1987vd,Suzuki:1990,Suzuki:2008,Suzuki:2009} and in $SU(3)$~\cite{Ishiguro:2022}.
 
   Maximize the following quantity locally
\begin{eqnarray}
R^a= \mathrm{Re} \tr\left\{\exp(i\theta_\mu^a(s)\lambda^a)U^{\dag}(s,\mu)\right\}, \label{RA}
\end{eqnarray}
where $\lambda^a$ is the Gell-Mann matrix and the sum over $a$ is not taken. In $SU(2)$, Eq.(\ref{RA}) leads us to
\begin{eqnarray}
\theta_\mu^a(s) = \tan^{-1}\left\{\frac{U^a(s,\mu)}{U^0(s,\mu)}\right\},\label{theta2}
\end{eqnarray}
where $U(s,\mu)=U^0(s,\mu)+ i\sum_a\sigma^aU^a(s,\mu)$. 

\subsection{Definition of Abelian monopoles on lattice}
\label{sec:6-2}
Now that the Abelian link fields are defined, it is necessary to define Abelian lattice monopoles. 

\par To be noted that it is impossible to define Abelian monopoles 
directly in terms of non-Abelian $U(s,\mu)$ on lattice, since lattice field theories are formulated with a finite lattice spacing on a finite lattice volume and so as a whole finite in principle. But VNABI Abelian monopoles in the continuum exist at a singular point of the gauge field as discussed in Section~\ref{sec:3}.

\par The unique reliable method ever known to define a lattice Abelian monopole is the one proposed in compact QED by DeGrand and Toussaint~\cite{DeGrand:1980eq}. They utilize the fact that the Dirac monopole has a Dirac string with a magnetic flux satisfying the Dirac quantization condition~\cite{Dirac:1931}. It is possible to count the number of the Dirac strings out of Abelian monopoles supposed to be situated on the dual lattice, the origin of which is shifted from that of the original one by $a(\beta)/2$ in all directions. The quantity is expected to become an Abelian monopole having a magnetic charge satisfying the Dirac quantization condition in the continuum limit.
 
 A plaquette variable 
$\theta_{\mu\nu}^a(s)\equiv \partial_\mu\theta_\nu^a(s)-\partial_\nu\theta_\mu^a(s)$ where $\theta_\mu^a(s)$ is an Abelian link field. It is decomposed into 
$\theta_{\mu\nu}^a(s)= \bar{\theta}_{\mu\nu}^a(s) +2\pi n_{\mu\nu}^a(s)$,
 where $\bar{\theta}_{\mu\nu}^a(s)\in [-\pi,\pi]$. 
 Then the integer $n_{\mu\nu}^a(s)\in [-2,2]$ 
could be regarded as a number of the Dirac string penetrating the plaquette, although the number can take $[-\infty,\infty]$ in the continuum theory. Then DGT~\cite{DeGrand:1980eq} defined a monopole current on lattice as 
\begin{eqnarray}
k_{\mu}^a(s) = -\frac{1}{4\pi}\epsilon_{\mu\nu\rho\sigma}
\partial_{\nu}\bar{\theta}_{\rho\sigma}^a(s+\hat{\mu}). 
\label{dgcur} 
\end{eqnarray}
Since the Dirac quantization condition~\cite{Dirac:1931} is essential for existence of Abelian monopoles in QCD, we adopt here the above lattice monopole definition~\cite{DeGrand:1980eq} for each global color $a$ and  study the continuum limit. 

    Since the monopoles satisfy the conservation condition $\partial'_{\mu}k^a_{\mu}(s)=\sum_\mu(k^a_{\mu}(s)-k^a_{\mu}(s-\hat{\mu})=0$,
  so that they exist as a closed loop on lattice. Without any additional gauge fixing, almost all monopole currents seem to belong to one very long connected loop and the monopole density 
 $\rho\propto \sum_{\mu,s}\sqrt{\sum_a(k^a_{\mu}(s))^2}$ is large. After a  smooth partial gauge-fixing such as MAG~\cite{Kronfeld:1987ri,Kronfeld:1987vd}, 
 $\rho$ becomes very small. The details depend on the lattice action and the method of an additional partial gauge fixing. 

\subsection{The string tension of the static potential}
\label{sec:6-3}
The mass-gap problem is deeply related to the color confinement of quantum chromodynamics (QCD). 
The Wilson loop is defined by 
\begin{eqnarray*}
W(C=r\times t)=\tr\left[\prod_{i\in C}U_i \right],
\end{eqnarray*}
where $C$ is a $r\times t$ rectangular loop and $U_i$ is a link gauge field~\cite{Wilson:1974}. When $t\to\infty$, the expectation value is expected to behave as 
$<W(c)> \to \exp[-tV(r)]$, where $V(r)$ can be regarded as a static potential between a static quark and anti-quark pair introduced into the YM theory. It is known to be described well as $V(r)=\sigma r-\alpha/r+constant $. Here $\sigma$ is the string tension and the second term is the Coulomb potential. The string tension $\sigma$ is a key quantity of color confinement~\cite{Wilson:1974}.   

    If the Abelian dual Meissner effect is the color-confinement mechanism, the non-Abelian color flux is well reproduced by the sum of the Abelian color flux from an Abelian Coulomb interaction and that from the solenoidal monopole current  
surrounding the Abelian flux~\cite{Koma:2003gq}. Hence $\sigma=\sigma_a=\sigma_m$ is expected to hold, where $\sigma_a$ ($\sigma_m$) is the string tension from Abelian (monopole) Wilson loop defined later.
 These are called as Abelian and monopole dominances. As shown below, we have various interesting numerical results suggesting the Abelian dual Meissner effect as the color confinement mechansim.

\subsection{Abelian and monopole dominances in Abelian projection scheme}
\label{sec:6-4}
  An Abelian Wilson loop is described by Abelian link fields $\theta_\mu^a(s)$ instead of non-Abelian link fields $U(s,\mu)$. It is gauge variant in general and hence very difficult to derive a static Abelian potential with the use of several hundreds of vacuum ensembles. However when performing a special Abelian projection called Maximal 
Abelian gauge (MAG)~\cite{Kronfeld:1987ri,Kronfeld:1987vd}, the vacuum ensemble of the diagonal Abelian link field  $\theta_{\mu}(s)$ becomes rather smooth. Numerical data showing $\sigma\sim\sigma_a\sim\sigma_m$ are obtained in MAG~\cite{Shiba:1994,Stack:1994,Bali:1996}.  
\subsection{Abelian and monopole dominances in the VNABI monopole case}
\label{sec:6-5}
The vacuum configuration is full of lattice artifact monopoles and it is not easy to get meaningful static potentials. 
In ~\cite{Suzuki:2008,Suzuki:2009}, the mechanism of non-Abelian color confinement is studied in SU(2) lattice 
gauge theory in terms of the Abelian fields and monopoles 
extracted from non-Abelian link variables
\textit{without adopting any gauge fixing}. To be noted that one can choose any color component with respect to Abelian and monopole fields without any Abelian projection. Hence this case corresponds to the Abelian monopoles coming from VNABI.
\begin{itemize}
\item The static quark-antiquark potential and force are 
computed with the Abelian and monopole Polyakov loop correlators, 
and the resulting string tensions are found to be identical to
the non-Abelian string tension.  
The Polyakov-loop operator~\cite{Polyakov:1975}
\begin{eqnarray} 
P(s)=\tr\Pi_{k=0}^{Nt-1}U(\vec{s}+k\hat{4},4)   \label{Polyakov}
\end{eqnarray}  
is known as the order parameter of the confinement-deconfinement  transition. Also, one can derive a static potential through Polyakov-loop 
correlations. 
\par Let us discuss an Abelian version of the Polyakov-loop operator
$P_A(s)$ which is decomposed into a product of contributions from Dirac strings of monopoles $P_{mono}(s)$ and from photons $P_{ph}(s)$: 
\begin{eqnarray}
P_A(s)&=&\exp\left[\sum_{k=0}^{N_t-1}(\theta_4(\vec{s}+k\hat{4},4)\right]=P_{mono}(s)\cdot P_{ph}(s), \label{A-pol}\\
P_{mono}&=&\exp{\left[-2\pi i\sum_{k=0}^{N_t-1}\sum_{\vec{s}'}D(\vec{s}+k\hat{4}-\vec{s}')
\partial'_\nu n_{\nu4}(\vec{s}')\right]}, \label{m-pol}\\
P_{ph}&=&\exp{\left[-i\sum_{k=0}^{N_t-1}\sum_{\vec{s}'}D(\vec{s}+k\hat{4}-\vec{s}')\partial'_\nu\bar{\theta}_{\nu4}(\vec{s}')\right]}, \label{ph-mon}
\end{eqnarray}
where 
$\theta_4 (s)= -\sum_s' D(s-s')[\partial'_{\nu}\theta_{\nu 4}(s')+\partial_4 (\partial'_{\nu}\theta_{\nu}(s'))]$,  
$\theta_{\mu 4}(s) = \bar{\theta}_{\mu 4}(s)+ 2\pi n_{\mu 4}(s)$ and 
$(-\pi < \bar{\theta}_{\mu 4}(s) \le \pi)$.
Here $D(s-s')$ is the lattice Coulomb propagator 
and $\partial'_{\nu}$ is a backward difference. Also 
$\partial_{\nu}\partial'_{\nu}D(s-s')=-\delta_{ss'}$.
\item To prove the Abelian dominance without any Abelian projection, 
there is a very powerful noise reduction multi-level method~\cite{Luescher:2001}. Actually, the perfect Abelian dominance is obtained~\cite{Suzuki:2008,Suzuki:2009}. These results are consistent with theoretical expectation using the character expansion~\cite{Ogilvie:1998wu,Faber:1998en}.
\item Monopole dominance \textbf{without Abelian projection}\\
The static potential from the monopole 
Polyakov loop correlation function is evaluated.
However, since Eq.(\ref{m-pol}) contains
the non-local Coulomb propagator $D(s-s')$
and the Polyakov loop is not written as 
a product of local operators along the time direction,
the multi-level method~\cite{Luescher:2001} cannot be applied.
Without such a powerful noise reduction method, 
it is hard to measure the Polyakov loop correlation function
at zero temperature with the present available computer resource.
Thus a finite temperature $T \neq 0$ system is considered 
in the confinement phase.
$T = 0.8~T_{c}$ is chosen~\cite{Suzuki:2008,Suzuki:2009}.
In order to examine the scaling behavior of the potential,
we simulate the Wilson action on the $24^3 \times (N_t=4,6,8)$ 
lattices.
The gauge coupling for each $N_t$ is chosen so as 
to keep the same temperature.
The spatial volume dependence of the potential
for the $N_{t}=6$ case is also evaluated.
\par Since the signal-to-noise ratio of the correlation functions of
$P_{\rm A}$, $P_{\rm ph}$ and $P_{\rm mon}$ are still very small with 
no gauge fixing,
a new noise reduction method~\cite{Suzuki:2008} is adopted.
For a thermalized gauge configuration,
many gauge copies applying random gauge transformations are produced.
Then we compute the operator for each copy, and 
take the average over all copies.
It should be noted that as long as a gauge-invariant operator is evaluated, 
such copies are identical, but not so here since a gauge-variant 
operator is evaluated.
The results obtained with this method 
are gauge-averaged, thus, gauge-invariant.      
\par      In practice, a few thousand of gauge 
copies are prepared for each independent gauge configuration.  Very good signals are obtained with respect to the potentials and the forces 
by differentiating the potential with respect to $R$. 
 Good Abelian and monopole dominances are obtained even without any additional gauge fixing reducing lattice artifact monopoles. This means 
$\sigma=\sigma_a^i=\sigma_m^i$ for color $i=1\sim 3$. The data also show a good scaling
 behavior with respect to the change of lattice spacing.
Also the volume dependence of the string
tension is found to be small. These results~\cite{Suzuki:2008,Suzuki:2009} suggest that although the lattice monopoles defined 
in Eq.(\ref{dgcur}) are gauge-dependent, 
we could get physical gauge-invariant pieces responsible 
for confinement, which show up after taking the gauge average.  
 \end{itemize}

\section{Block-spin transformation studies of VNABI monopoles}
\label{sec:7}
Next, the  existence of the continuum limit of the lattice Abelian monopoles is crucial if VNABI Abelian monopoles play a key role in the mass gap. 

 The renormalization-group (RG) study~\cite{Wilson:1972} utilizing a block-spin transformation is a powerful method to study the continuum limit in the framework of lattice field theories like a $\phi^4$ theory~\cite{Aizenman:1982,Frohlich:1982}. 
 
The idea of the block spin with respect to Abelian monopoles on lattice was first introduced by Ivanenko et al.~\cite{Ivanenko:1991wt} and applied to the study obtaining an infrared effective monopole action in Ref.~\cite{Shiba:1994db}. An $n$ blocked monopole has a total magnetic charge inside the $n^3$ cube and is defined on
a blocked reduced lattice with the spacing $b=na$. 
The respective magnetic currents for each color are defined as
\begin{eqnarray}
k_{\mu}^{(n)}(s_n) &=& \frac{1}{2}\epsilon_{\mu\nu\rho\sigma}
\partial_{\nu}n_{\rho\sigma}^{(n)}(s_n+\hat{\mu}) \nonumber\\
    & = & \sum_{i,j,l=0}^{n-1}k_{\mu}(ns_n 
    +(n-1)\hat{\mu}+i\hat{\nu}
     +j\hat{\rho}+l\hat{\sigma}), \label{excur}\\
n_{\rho\sigma}^{(n)}(s_n) &=& \sum_{i,j=0}^{n-1}
n_{\rho\sigma}(ns_n+i\hat{\rho}+j\hat{\sigma}),\nonumber
\end{eqnarray}
where $s_n$ is a site number on the reduced lattice and the color indices are not shown explicitly.
For example,
\begin{eqnarray*}
 k_{\mu}^{(2)}(s_2)&=&
\sum_{i,j,l=0}^{1}k_{\mu}(2s_2+\hat{\mu}+i\hat{\nu}
     +j\hat{\rho}+l\hat{\sigma}),\\
k_{\mu}^{(4)}(s_4)&=&\sum_{i,j,l=0}^{3}k_{\mu}(4s_4+3\hat{\mu}+i\hat{\nu}
     +j\hat{\rho}+l\hat{\sigma}) \nonumber \\
            &=&\sum_{i,j,l=0}^{1}k_{\mu}^{(2)}(2s_4+\hat{\mu}+i\hat{\nu}
     +j\hat{\rho}+l\hat{\sigma}).
\end{eqnarray*}
These equations show that the relation between $k_{\mu}^{(4)}(s_4)$ and $k_{\mu}^{(2)}(s_2)$ is similar to that between $k_{\mu}^{(2)}(s_2)$ and $k_{\mu}(s)$ and hence one can see the above equation (\ref{excur}) corresponds to the usual block spin transformation.
After the block spin transformation, the number of short lattice artifact  monopole loops decreases while loops having larger magnetic charges appear. For details, see Ref.~\cite{Suzuki:2017lco}.  Considering the fact that an $n$ blocked monopole is defined by the sum of $n^2$  
$\bar{\theta}_{\rho\sigma}(s)$ of a size $1\times 1$ on 6 enlarged plaquettes and 
the condition $\bar{\theta}_{\mu\nu}(s)\in [-\pi,\pi)$, 
one sees 
$-(3n^2-1)\le k_{\mu}^{(n)}(s_n) \le (3n^2-1)$. In the $n\to\infty$ limit, $k_{\mu}^{(n)}(s_n)$ can take any integer as in the continuum monopole.
   
\subsection{The continuum limit of the monopole density}
\label{sec:7-1}
If the lattice Abelian monopoles exist in the continuum limit, the monopole density must have a finite continuum limit. 
The monopole density behavior under a block-spin renormalization group~\cite{Shiba:1994db} has been studied both in $SU(2)$~\cite{Suzuki:2017lco} and in $SU(3)$~\cite{Suzuki:2023}. The density of the blocked monopole is defined as
\begin{eqnarray}
\rho\propto \frac{\sum_{\mu,s_n}\sqrt{\sum_a(k_{\mu}^{(n)a}(s_n))^2}}{4\sqrt{3}V_nb^3}.  \label{density}
\end{eqnarray}

\par
\begin{figure}[thb]
  \begin{center}
      \caption{\small Monopole density in $SU(2)$~\cite{Suzuki:2017lco} }
      \label{Rho_SU2}
     \includegraphics[width=8cm]{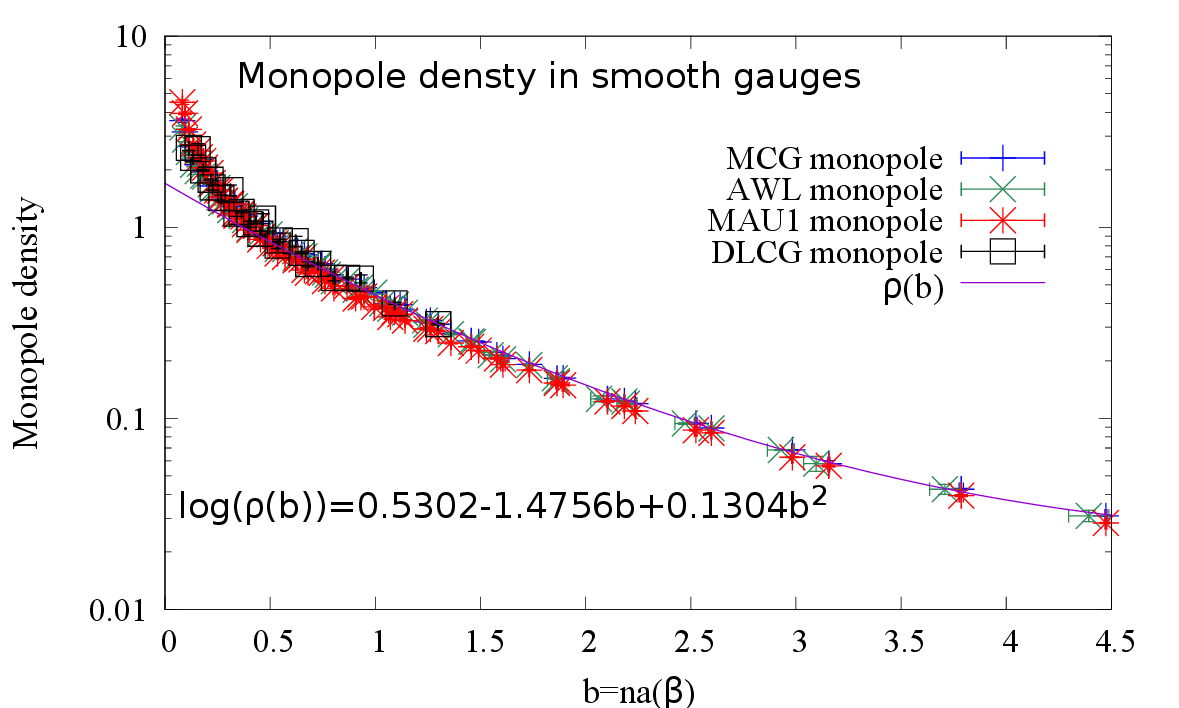} 
  \end{center}
  \end{figure}

 The lattice thermalized vacuum is however contaminated with a large amount of lattice artifact monopoles. To reduce such lattice artifacts corresponding to perturbative ultraviolet fluctuations is very important. Here the following techniques smoothing the vacuum are introduced. 
\begin{enumerate}
  \item An improved gluon action is used.  In $SU(2)$~\cite{Suzuki:2017lco},  the tree level tadpole improved action of the form ~\cite{Alford:1995hw,Bornyakov:2005iy} is adopted for the coupling constants between $3.0$ and $3.9$. 
  \item
The best way to reduce the lattice artifact monopoles is to adopt additional non-local partial gauge fixing. In $SU(2)$ Ref.~\cite{Suzuki:2017lco} introduces four independent different gauge fixings called as the maximal center gauge (MCG)~\cite{DelDebbio:1996mh,DelDebbio:1998uu}, the direct Laplacian center gauge (DLCG)~\cite{Faber:2001zs}, the maximal Abelian Wilson loop gauge (AWL)~\cite{Suzuki:2017lco} and the maximally Abelian gauge~\cite{Kronfeld:1987ri,Kronfeld:1987vd} + subsequent $U(1)$ Landau gauge(MAU1).
\end{enumerate}
The density (\ref{density}) depends originally on three parameters
$\beta$, the number of times of blocking $n$ and the lattice volume $V$, that is , $\rho(\beta, n, V)$. Both in the above $SU(2)$ and $SU(3)$ studies, $48^4$ and $24^4$ lattices are adopted and the number of times of the block-spin transformation considered is $n=1,2,3,4,6,8,12$ on $48^4$. The results obtained on $48^4$ in Ref.~\cite{Suzuki:2017lco} are shown in Fig.~\ref{Rho_SU2}. 
%%%%%
%%% volume dependence
\begin{figure}[htb]
\caption{\label{fig_MCG3} Volume dependence of VNABI monopole density in
the case of MCG in $48^4$ and $24^4$ tadpole improved gauge action.  The data for $3.0\le\beta\le 3.6$ and $1\le n\le 6$ alone are plotted for comparison.~\cite{Suzuki:2017lco}}
\centering
\includegraphics[width=8cm,height=6.cm]{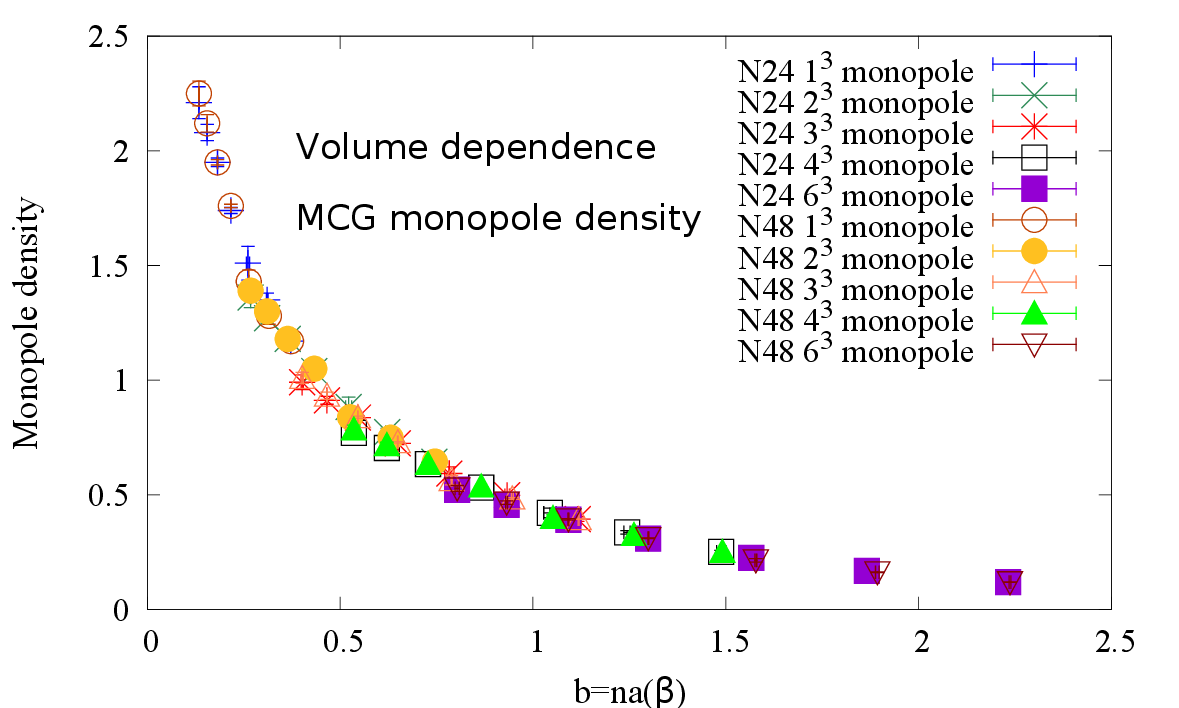}
 \vspace{-0.3cm}
\end{figure}

%%%%%  
  
The above results are summarized as follow:
\begin{enumerate}
  \item The density $\rho(a(\beta),n, V)$ is found to be a function of $b=na(\beta)$ alone, that is, $\rho(b)$ up to the 12 times block-spin transformations for $\beta=3.0\sim 3.9$ in Fig.~\ref{Rho_SU2} ($SU(2)$).    $\rho(b)$ corresponds to the  infrared fixed point under the block-spin renormalization group. {\bf They show clearly that the non-trivial continuum limit exists with respect to the Abelian monopoles in $SU(2)$.} Similar results are obtained also in $SU(3)$~\cite{Suzuki:2023}.
  \item The volume dependence is also studied in $SU(2)$ when the two data on $48^4$ and $24^4$ lattices in MCG are plotted for the same $\beta$ region $(3.0\le\beta\le3.6)$ and the blocking steps $(1\le n\le 6)$ as shown in Fig.\ref{fig_MCG3}. Sizable finite volume effects are seen for $\beta=3.7$ only (not shown in the figure) when lattice size for $L=24$ becomes $La  < 2.7/ \sqrt{\sigma} $. Volume dependence for $(3.0\le\beta\le3.6)$ is very small as seen from Fig.\ref{fig_MCG3}.
  \item It is very interesting to note that {\bf $\rho(b)$ is independent of the choice of non-local partial gauge fixings reducing lattice artifact short monopole loops in $SU(2)$. The gauge independence is naturally expected in the continuum limit.} 
\end{enumerate}
   
\subsection{Inverse Monte-Carlo method and an infrared effective monopole action}
\label{sec:7-2}
\begin{figure}[tbh]
  \begin{center}
    \begin{tabular}{c}
     \hspace*{-4cm}
      \begin{minipage}{0.8\hsize}
      \caption{\small Self coupling $F(1)$~\cite{Suzuki:2017zdh} }
      \label{F1_SU2}
        \begin{center}
     \includegraphics[width=8cm]{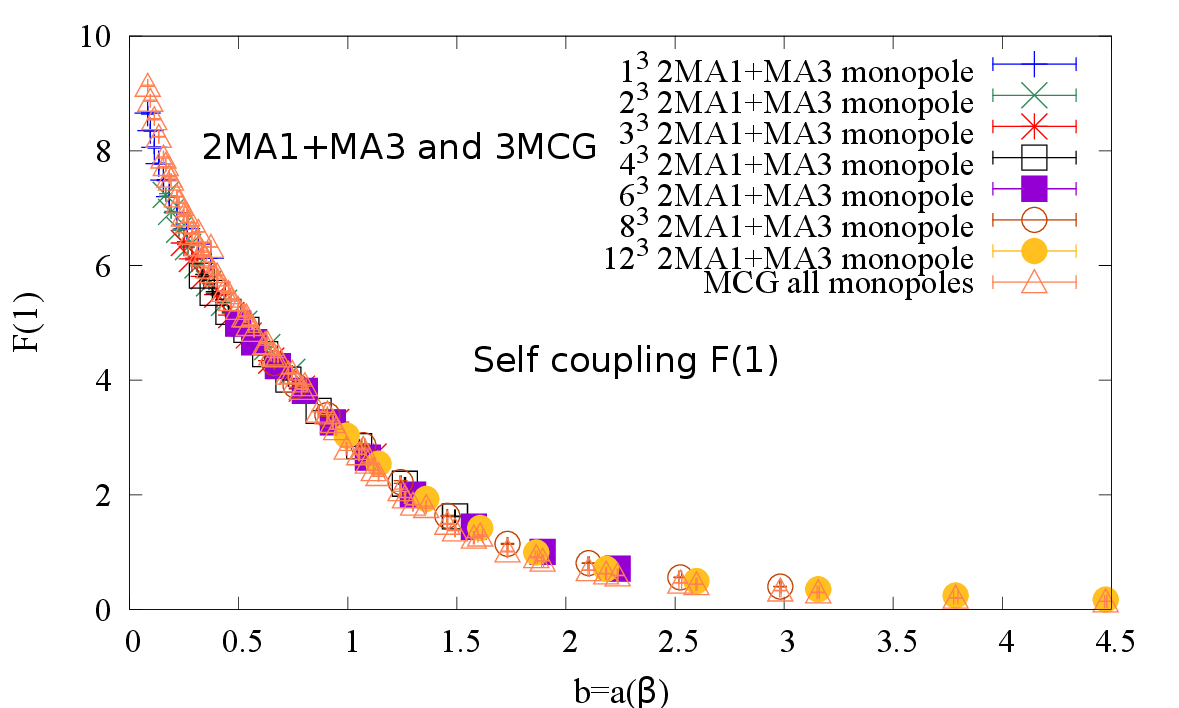} 
        \end{center}
      \end{minipage}
      \hspace*{-4cm}      
      \begin{minipage}{0.8\hsize}
\caption{\small Nearest neighbor coupling 
$F(2)$~\cite{Suzuki:2017zdh}}\label{F2_SU2}
        \begin{center}
          \includegraphics[width=8cm]{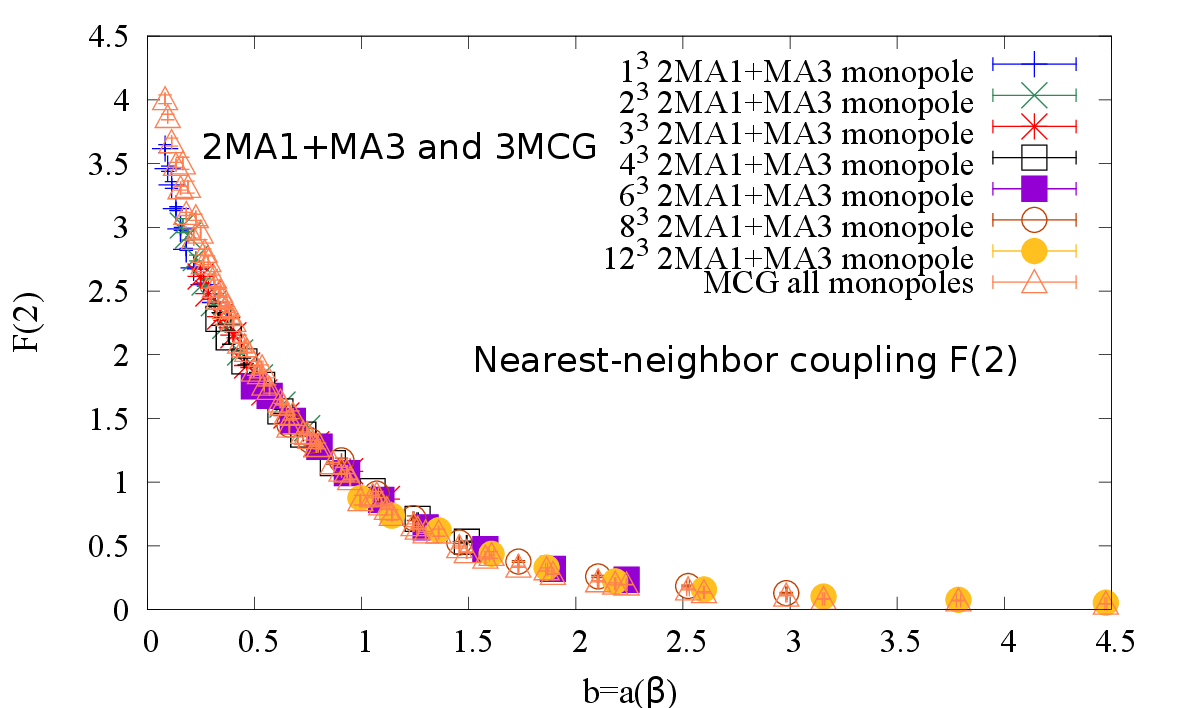}
        \end{center}
      \end{minipage} 
\end{tabular}
\end{center}
\end{figure}      
The effective action $S(k)$ for Abelian monopoles $\{k_\mu^a(s)\}$  is defined  as follows~\cite{Shiba:1994db}:
\begin{eqnarray*}
e^{-{\cal S}[k]}&=&\int DU(s,\mu)e^{-S(U)}
\times \prod_a \delta(k_\mu^a(s)-\frac{1}{2}\epsilon_{\mu\nu\rho\sigma}\partial_\nu n_{\rho\sigma}^a(s+\hat{\mu})),
\end{eqnarray*}
where $S(U)$ is the original gauge action. When the block-spin transformation of the Abelian monopoles is done, the infrared effective action for blocked monopoles $\{k_{\mu}^{(n)}(s_n)\}$ is evaluated as
\begin{eqnarray}
&&e^{-{\cal S}[k^{(n)}]}=\Pi_{s,\mu}\sum_{k_\mu(s)=-\infty}^{\infty}
\delta(\partial'_{\mu}k_{\mu})e^{-{\cal S}[k]}\nn\\
&&\times\delta(k_{\mu}^{(n)}(s_n)-\sum_{i,j,l=0}^{n-1}k_{\mu}(ns_n+(n-1)\hat{\mu}+i\hat{\nu}+j\hat{\rho}+l\hat{\sigma})).
\label{blockmonoact}
\end{eqnarray}
Then one gets the renormalization flow of infrared effective monopole actions as ${\cal S}[k]\to {\cal S}[k^{(1)}]\to {\cal S}[k^{(2)}] \ldots $. 

It is possible to determine ${\cal S}[k^{(n)}]$ in Eq.(\ref{blockmonoact}) from the monopole current ensemble $\mbra{k_{\mu}^a(s)}$ with the aid of an inverse 
Monte-Carlo method first developed by Swendsen~\cite{Swendsen:1984} 
and extended to closed monopole currents in MAG  by Shiba and Suzuki~\cite{Shiba:1994db}. 
Practically, one has to 
restrict the number of interaction terms of monopoles. It is natural to assume that monopoles which are far apart do not interact strongly and hence to take into account only short-ranged local interactions of the monopoles. As an example done in Ref.~\cite{Kato:1998}, they considered self and Coulomb two point interactions  and four and six point interactions in MAG.  
It is found that four and six point interactions  are necessary but could be neglected safely for $b\ge 1.5 \sigma_{phys}^{-1/2}$. Short-ranged two-point interactions are found to be dominant  for large $b$ regions. 

      More elaborated analyses in $SU(2)$~\cite{Suzuki:2017zdh} were done with the help of the tadpole improved gauge action. To apply the method to Abelian monopoles from VNABI and to study gauge independence of the results, more precise gauge fixings as done in the case of the monopole density~\cite{Suzuki:2017lco}. The coupling constants $F(i)$ depend  originally
on $a(\beta)$ and the number of times of the block spin transformation $n$ and the volume $V$. Numerical results show that the all two point coupling constants are a function of $b=na(\beta)$. {\bf Beautiful scaling behaviors are seen  like the above case of the monopole density. Volume dependence is shown to be small.
Namely the infrared monopole effective action ${\cal S}[k^{(n)}]$ described by the coupling constants $F(i)$ is very near to the renormalized trajectory corresponding to its continuum limit.} See the results of the first two coupling constants in Fig.~\ref{F1_SU2}, Fig.~\ref{F2_SU2}. {\bf The results in global color invariant MCG and non-invariant MAU1 gauges are almost equal which suggests gauge independence.} If the results correspond to the continuum limit, they must not depend on the additional gauge fixing smoothing the monopole vacuum.

\par Let us list interesting results obtained after numerically getting the infrared effective monopole action. 
\begin{itemize}
\item It is possible to get the monopole action in the continuum limit by applying the method called blocking from the continuum~\cite{ref:BFC,Fujimoto:1999ci}. 
\item When use is made of Berezinskii-Kosterlitz-Thouless (BKT) transformation~\cite{Berezinskii:1971,Kosterlitz:1973}, {\bf the infrared monopole action can be transformed into the string model action~\cite{Chernodub:1999} and the dual Abelian Higgs model~\cite{Banks:1977,Kato:1998,Chernodub:1999,Chernodub:2000A,Suzuki:2017zdh}.}
\item Since large $b=na(\beta)$ corresponds to the strong-coupling region in the string model, the string tension and the lowest glueball mass can be evaluated \textit{analytically}  with the use of the strong-coupling expansion. The almost perfect action~\cite{Chernodub:2000ax} including  2-point, 4-point and 6-point interactions gives us $\sqrt{\sigma}\simeq 1.3\sqrt{\sigma_{phys}}$ for $b\ge 1.0\ \ (\sigma_{phys}^{-1/2})$, whereas the lowest scalar glueball mass is kept to be near $M(0^{++})\sim 3.7\sqrt{\sigma}$~\cite{Lucini:2004}.  
\item When one adopts  the effective action composed of 10 simple quadratic interactions alone, it is possible 
to explain analytically the scaling function of the squared monopole density determined numerically for large $b$ region $b>1.2\ (\sigma_{phys}^{-1/2})$. For details, see Ref~\cite{Suzuki:2017zdh}.
\end{itemize}

\section{Condensation of VNABI monopoles}
\label{sec:8}
Based on the monopole behaviors in the QCD vacuum, let us now discuss color confinement due to the Abelian monopole condensation in YM. 
\par   First, the confinement-deconfinement transition of lattice compact QED is a good example showing that energy-entropy balance of monopoles play actually a key role in the dual Meissner picture. The QED partition function in the Villain form~\cite{Villain:1975,Janke:1985} is
\begin{eqnarray}
Z_V &=& \prod_{s,\mu} \int_{-\pi}^{\pi}d\theta(s,\mu)\prod_{s,\mu >\nu}\sum_{n_{\mu\nu}(s)=-\infty}^{\infty}
\exp(-\frac{\beta_V}{2}\sum_{s,\mu >\nu}
[\theta_{\mu\nu}(s)-2\pi n_{\mu\nu}(s)]^2), \label{villain}
\end{eqnarray}
where the plaquette variable $\theta_{\mu\nu}(s)\in(-4\pi,4\pi)$ is given 
by the link angles $\theta(s,\mu)\in[-\pi,\pi)$ 
as 
$\theta_{\mu\nu}(s)=\theta(s,\mu)+\theta(s+\hat\mu,\nu)-\theta(s+\hat\nu,\mu)-\theta(s,\nu)$.
A dual transformation can be done exactly in this model, leading us to a partition function describing a monopole Coulomb gas
~\cite{Banks:1977,Peskin:1978,Frolich:1986,Smit:1991}:
\begin{eqnarray}
Z_m &=& (\prod_{s,\mu}\sum_{m_{\mu}(s)=-\infty}^{\infty})
(\prod_s \delta_{\partial'_{\mu}m_{\mu}(s),0})\exp( -2\pi^2\beta_V \sum_{s, s',\mu}m_{\mu}(s)D(s-s')m_{\mu}(s')),
 \label{zmono}
\end{eqnarray}
where $D(s-s')$ is the lattice Coulomb propagator and 
$\partial'$ is the backward difference. Here $m_{\mu}(s)$ 
is a monopole current:
\begin{equation}
m_{\mu}(s) = \frac{1}{2}\epsilon_{\mu\nu\rho\sigma}
\partial_{\nu}n_{\rho\sigma}(s+\hat{\mu}), \label{mcur} 
\end{equation}
which is defined on a link of the dual lattice 
 and takes $(-\infty,\infty)$. 
Note that the coupling constant in (\ref{zmono}) satisfies the 
Dirac quantization condition between electric and magnetic charges.
One can prove the monopole condensation for small $\beta_V$ from energy-entropy balance~\cite{Shiba:1994QED}, since 
the action (\ref{zmono}) as approximated well as 
$2\pi^2\beta_V D(0)L$ 
and the (bulk) 
entropy $\sim$ $L\times \textrm{ln}7$ where $L$ is the monopole loop length
~\cite{Banks:1977,Peskin:1978,Frolich:1986,Smit:1991}. To evaluate the energy (action), only the dominant monopole currents with charge $\pm1$ are considered. 
The critical $\beta_V$ under which the entropy dominates over the energy is estimated to be 
$\beta_V^c =$ \textrm{ln}7/($2\pi^2 D(0))=.637$ 
~\cite{Banks:1977} which is in good 
agreement with the Monte-Carlo data $\beta_V^c =.645$~\cite{Jersak:1985}.

\par Now that infrared effective monopole actions in YM are derived numerically as above in Section~\ref{sec:7}, let us go to the discussion about the monopole condensation on the basis of the energy-entropy balance  as a clue  to color confinement.
 
\begin{figure}[tb]
\caption{Action/Length ($S(k)/L$)  of the color=1 (left) and  the color=3 (right) monopoles ~\cite{Suzuki:2024}}
\label{AL}  
  \begin{minipage}[b]{0.5\linewidth} 
    \centering
 \includegraphics[keepaspectratio, scale=0.38]{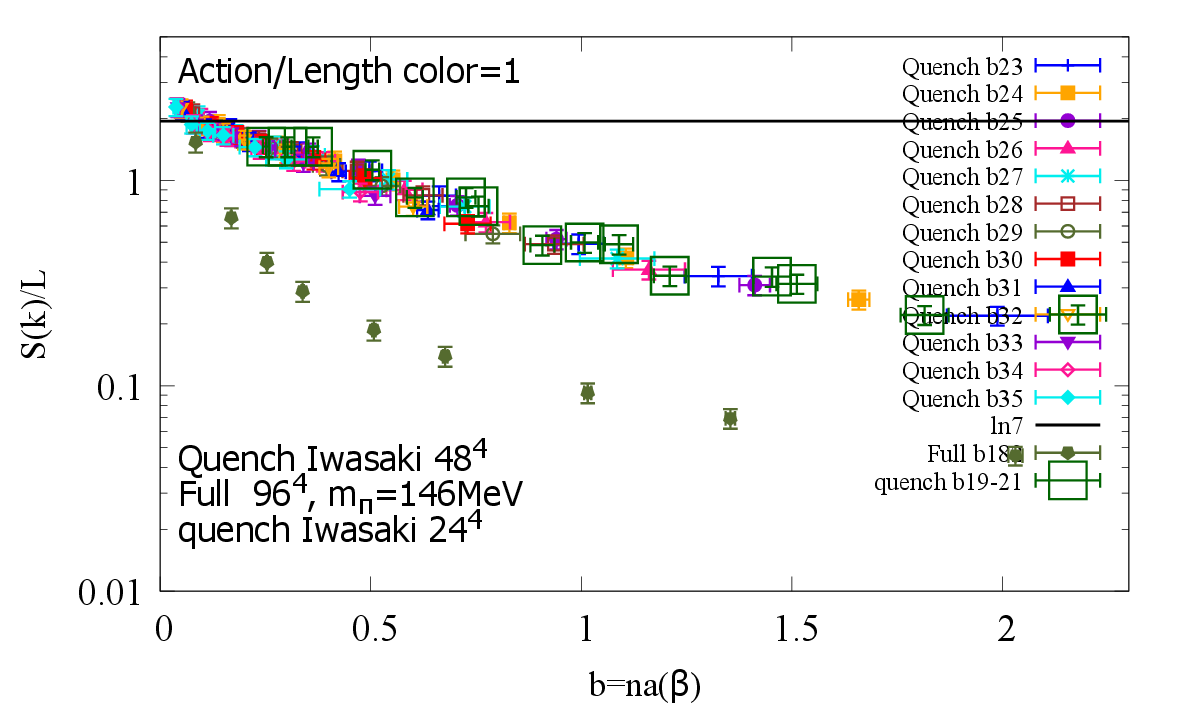}
  \end{minipage}
  \begin{minipage}[b]{0.5\linewidth}
    \centering
 \includegraphics[keepaspectratio, scale=0.38]{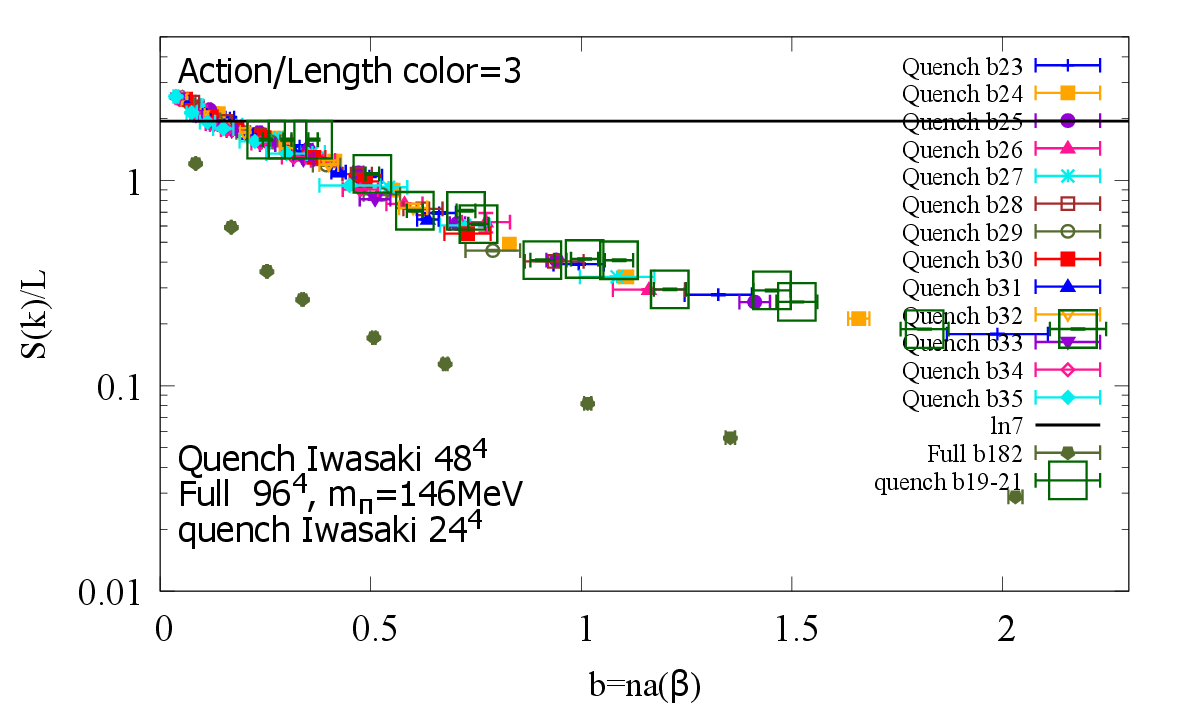}
  \end{minipage}  
\end{figure}
\begin{figure}[tb]
\caption{Loop length histogram of percolating monopoles on  $24^4$ of color 1  at $\beta=1.9$ (left) and of color 3 at $\beta=2.1$~\cite{Suzuki:2024}}
\label{MD}  
  \begin{minipage}[b]{0.5\linewidth} 
    \centering
 \includegraphics[keepaspectratio, scale=0.4]{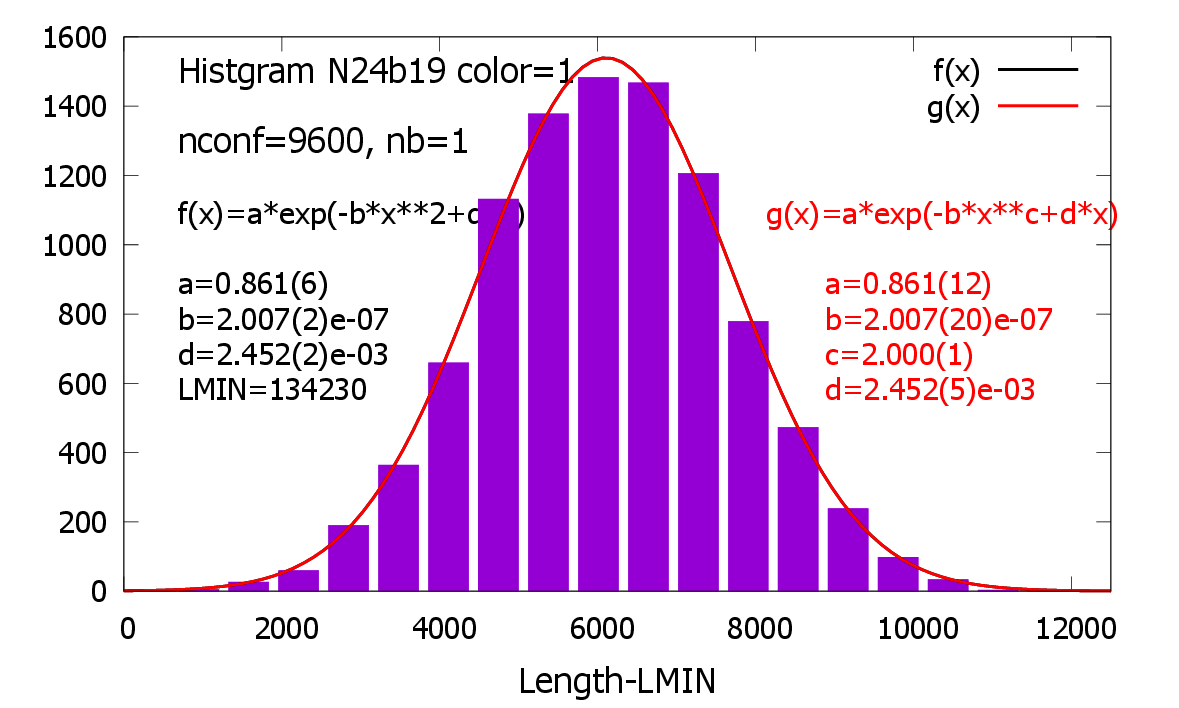}
  \end{minipage}
  \begin{minipage}[b]{0.5\linewidth}
    \centering
 \includegraphics[keepaspectratio, scale=0.4]{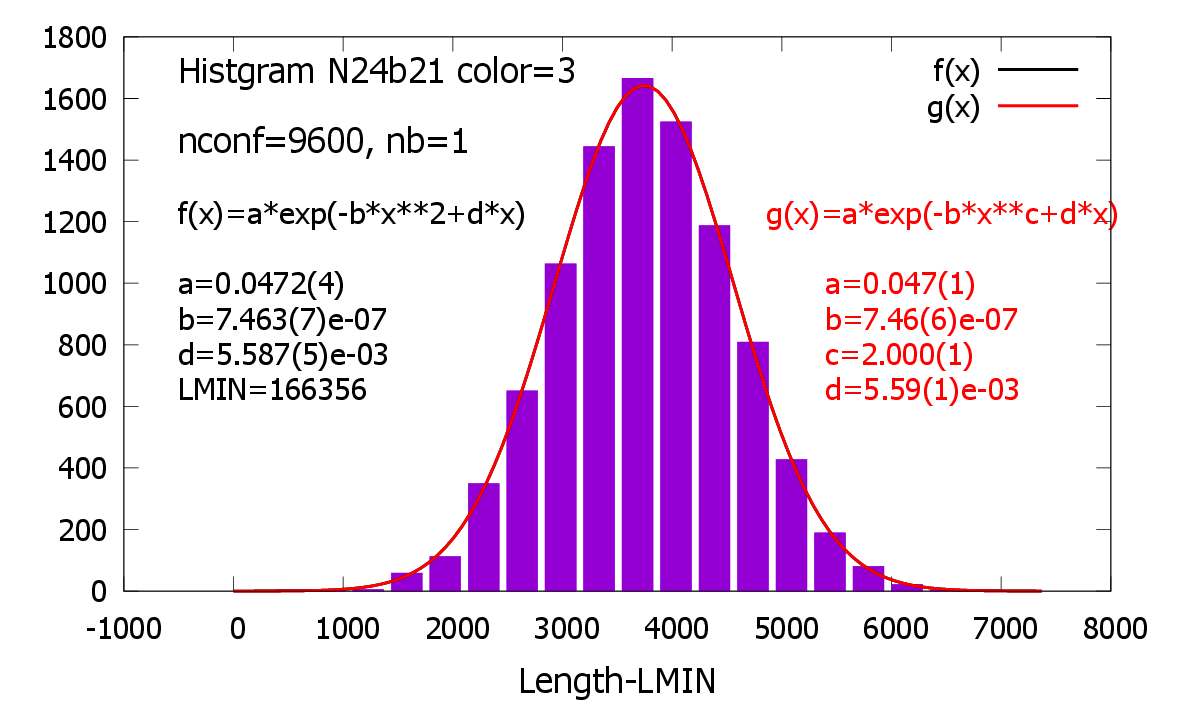}
  \end{minipage}  
\end{figure}

    Since the monopole currents are conserved, they form closed loops on the dual links. The distribution of the monopole loops are known to be composed of a very long percolating loop running over the whole volume and some short ultraviolet loops. See \cite{Chernodub:2004B,Suzuki:2017lco} with respect to
 $SU(2)$ and \cite{Suzuki:2024} with respect to $SU(3)$.  In $SU(3)$,  the Iwasaki improved gauge action is adopted from $\beta=1.9\sim 2.5$ on $24^4$ and $48^4$.  Fig.~\ref{AL} shows that the total monopole action is proportional to the percolating monopole length $L$. The entropy of monopole currents of length $L$ can be expressed essentially as $\textrm{ln}(\mu^L)$, where $\mu$ is some positive number. When the monopoles obey the random walk, $\mu=7$ in four dimensions as seen in compact QED. Here since we are considering also the blocked monopoles, $\mu$ is not fixed theoretically. The monopole partition function is hence well approximated by the sum of the monopole loop distribution function $D(L)$ over the loop lengths of the monopoles:
\begin{eqnarray}
D(L)\propto \mu^L e^{-S(L)}=e^{\gamma(b) L},
\end{eqnarray}
where $\gamma(b)=\textrm{ln}\mu-f_1(b)$ and $S(L)=f_1(b)L$. When the lattice volume is finite, the monopole length $L$ can not become infinite and so there must exist a certain cut depending on the lattice volume. Following Ref.~\cite{Chernodub:2004B},  we get
\begin{eqnarray}
D(L)=e^{-\alpha(b,V) L^{\eta}+\gamma(b) L}, \label{DL}
\end{eqnarray}
where $\alpha, \eta, \gamma$ are some parameters. In (\ref{DL}), there can exist a power law term coming from the ultraviolet short loops, but it is negligible as checked in Ref.~\cite{Chernodub:2004B}. The function (\ref{DL}) can reproduce well the actual distribution of percolating loops as shown in Fig.~\ref{MD} where monopoles of color 1 of 9600 configurations on $24^4$ at $\beta=1.9$ are used as an example. The parameter $\eta$ is found  to be almost 2.0 showing the Gaussian distribution. The same situations are seen clearly in all other cases irrespectively of color, $\beta$ and number of blocking times $n$ on $24^4$.  Hence  $\eta=2.0$ is adopted  hereafter. The peak of the distribution is then given by 
\begin{eqnarray} 
L_{max}=\gamma(b)/(2\alpha(b,V)).
\end{eqnarray}

\begin{figure}[htb]
\begin{center}
\begin{tabular}{c}
     \hspace*{-4cm}
\begin{minipage}{0.8\hsize}
\caption{\small Entropy-Energy $\gamma=\textrm{ln}\mu-f_1$\\
  of the color=1~\cite{Suzuki:2024} \label{FQ_ic1}} 
    \centering
 \includegraphics[width=8cm,height=6.cm]{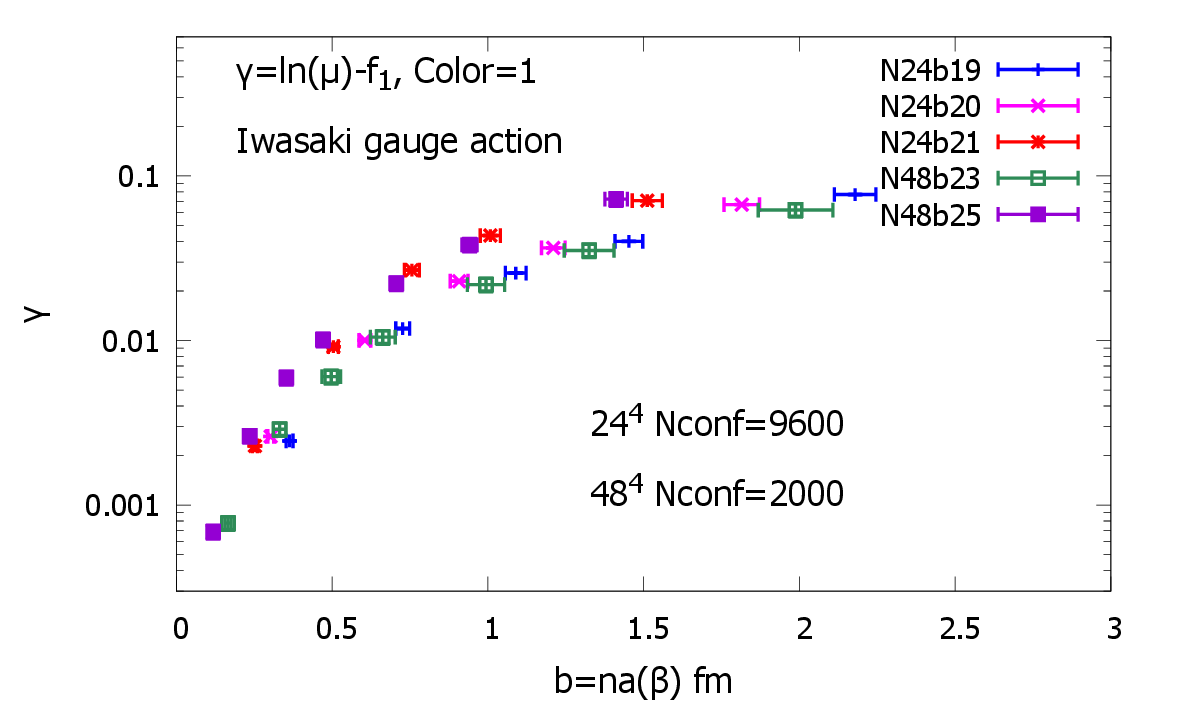}
\end{minipage}
      \hspace*{-3cm}      
\begin{minipage}{0.8\hsize}
\caption{\small Entropy-Energy $\gamma=\textrm{ln}\mu-f_1$\\
  of the color=3~\cite{Suzuki:2024} \label{FQ_ic3}} 
    \centering
 \includegraphics[width=8cm,height=6.cm]{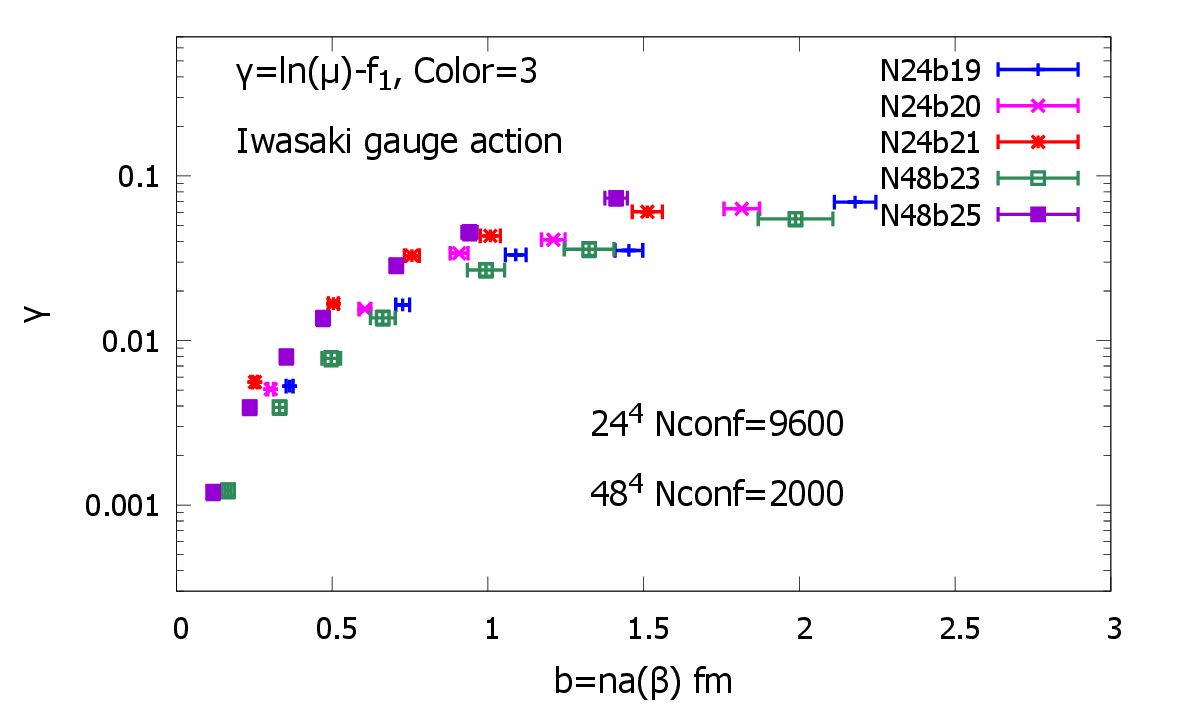} 
 \end{minipage}
 \end{tabular}
 \end{center}
\end{figure}

The monopole density $\rho$ in $SU(3)$ showing the similar scaling to that observed  in  Fig.~\ref{Rho_SU2} of $SU(2)$ and the definition of the monopole density (\ref{density}) give  
\begin{eqnarray}
\rho \propto L_{max}/V,
\end{eqnarray}
so that one sees $\alpha(b,V)=A(b)/V$. These parameters are fixed from the analyses of loop distributions as seen from an example of Fig.~\ref{MD}. However, on larger lattices,
it is difficult to adopt so many configurations. Hence on $48^4$, we first use 2000 configurations. Assuming the Gaussian distribution, we can fix the parameters as 
\begin{eqnarray}
\alpha=\frac{1}{2}\frac{1}{<L^2>-<L>^2},\ \ \ \ \gamma=\frac{<L>}{<L^2>-<L>^2},\label{AG}
\end{eqnarray}
where $<L^2>$ and $<L>$ are determined from the histograms. To evaluate the errors of the parameters, we adopt the bootstrap method~\cite{Chernodub:2004B} by generating randomly  2000 sets of 2000 configurations.  We plot $\gamma(b)=\textrm{ln}\mu-f_1(b)$ of the color=1 case in Fig.~\ref{FQ_ic1} and of the color=3 case in Fig.~\ref{FQ_ic3}. {\bf Note that these data of $\gamma(b)$ are all positive indicating that the entropy of the monopole loops dominates over the energy. The similar behaviors are observed also in $SU(2)$~\cite{Chernodub:2004B}. Hence monopole condensation is realized for all $b=na(\beta)$ regions in $SU(2)$ and $SU(3)$ YM theory.} 

\section{Summary and Remarks}
The YM mass gap problem is known to be deeply related to color confinement in QCD. As a promizing idea of color confinement, there is the dual Meissner effect caused by condensation of Abelian magnetic monopoles. On the standpoint, it is crucial how to derive Abelian magnetic monopoles rigorously from QCD composed of color electric gluon and quark fields alone. The first rigorous approach was proposed by 'tHooft~\cite{tHooft:1981ht} where a partial gauge fixing of $SU(3)$ to $U(1)^2$ is introduced. Then there appear Abelian magnetic monopoles in the remaining $U(1)^2$ channel.
But unfortunately the Abelian projection approach crucially depends on the way of the partial gauge fixing and so is very unnatural. The author~\cite{Suzuki:2014wya} proposed a new method leading us to Abelian magnetic monopoles from QCD rigorously on the assumption that gauge fields contain a line-like singularity of the Dirac type. Then VNABI occurs and VNABI is found to be equal to an Abelian magnetic monopole current with 8 color components in $SU(3)$.  In this work how the YM mass gap problem~\cite{CMI:2000mp} is solved on the basis of VNABI Abelian monopoles summarizing the results of the old works done by the author and his group members.
\begin{enumerate}
\item The VNABI Abelian monopoles satisfy the Abelian conservation conditions. In $SU(2)$ ($SU(3)$), there arises $(U(1)_m)^3$ ($(U(1)_m)^8$) symmetries kinematically. Hence when the Abelian monopole condensation occurs with respect to $(U(1)_m)^3$ ($(U(1)_m)^8$), color confinement and the finite mass gap of $SU(2)$ ($SU(3)$) YM is realized~\cite{Suzuki:2009,Suzuki:2017lco,Suzuki:2024}. 
  \item The dual Ginzburg-Landau model~\cite{Suzuki:1988} can be formulated representing the color confinement mechanism based on condensation of the VNABI Abelian monopoles. By solving two types of equations with respect to full Green functions, it is possible to show how the finite mass gap appears when VNABI Abelian monopole condensation occurs~\cite{Maedan:1990}. The dual gauge field becomes massive, whereas the propagator of the original gauge field has an extra term having a mass parameter. But the extra term does not produce a simple pole, but gives rise to a linear static potential.    
  \item VNABI Abelian monopoles are discussed rigorously in the framework of lattice field theory on a finite volume $V$ with a finite lattice distance $a(\beta)$. The string tension of the static potential between a pair of static quark and antiquark pair is regarded as a typical quantity showing color confinement and the finite mass gap of YM. If the Abelian dual Meissner effect is the mechanism of color confinement, the string tension $\sigma$ can be explained by the contribution from the solenoidal monopole current. Hence $\sigma=\sigma_a=\sigma_m$ is expected. The relation is quite well reproduced especially in $SU(2)$ numerical simulations~\cite{Suzuki:2009}, although the studies of the scaling and the volume effect are not yet enough.
  \item When the block-spin transformation with respect to lattice monopoles   is introduced, it is possible to prove the existence of the continuum limit of lattice Abelian monopoles~\cite{Shiba:1994db}. Especially in $SU(2)$, with the help of four smooth gauge fixings (MCG, DLCG, AWL and MAU1) and an improved gluon action, 
the monopole density $\rho(a(\beta),n,V)$ and the dominant coupling constants of infrared effective monopole action $f_i(a(\beta),n,V)$ show beautiful scaling behaviors $\rho(a(\beta),n,V)\to \rho(b=na(\beta))$ and $f_i(a(\beta),n,V)\to f_i(b=na(\beta))$ for $\beta=3.0\sim 3.9$ and $n=1,2,3,4,6,8,12$ on $48^4$~\cite{Suzuki:2017lco,Suzuki:2017zdh}. The scaling behavior strongly suggests the existence of the continuum limit of VNABI Abelian monopoles. In the case of infrared effective monopole action, the inverse Monte-Carlo method~\cite{Shiba:1994db} is adopted.   
  \item Energy-entropy arguments play an important role in explaining the confinement-deconfinement transition in compact QED. In the case of QCD, monopole entropy is not simply given by $\textrm{ln} 7$, since blocked monopoles are considered. The monopole entropy can be estimated by measuring the monopole loop distributions~\cite{Chernodub:2004B}. Monopole energy is found to be well approximated by $f_1(b) L$ where $f_1(b)$ is the self-coupling constant and $L$ is the loop length. Using the monopole entropy determined from the loop distribution and the energy determined from the coupling constant $f_1(b)$, it is possible to show that the entropy always dominates over the energy~\cite{Chernodub:2004B,Suzuki:2024}. This suggests the monopole condensation. 
\item   
  From the above results of numerical studies, one could further expect to prove the existence of the finite mass gap in a mathematically rigorous way. But there are many problems to be clarified.
\begin{itemize}
 \item  First of all,  it is to be noted that the usual Wightman~\cite{Wightman:1964} axiom regarding the field operator as an operator valued distribution with  $C^{\infty}$ support must be extended, since then VNABI can not exist.  
 \item As shown in Section~\ref{sec:5}, the system considered here is formulated as an extended version of Zwanziger formalim~\cite{Zwanziger:1971} describing a system of QED containing Dirac monopoles. {\bf The axiom must be extended in such a way including an indefinite metric and non-locality~\cite{Brand:1979,Mund:2006}. In the YM theory with VNABI, these problems are more involved}.      
  \end{itemize}

\end{enumerate}

%operator-valued hyperfunction
%Volume limit and renormalization study
%Smoothing lattice monopoles

\acknowledgments
The author acknowledges many collaborators in Kanazawa group  studying color confinement and monopoles in QCD continued till 2010. Special thanks are given to Hiroshi Shiba for his finding out an important inverse Monte-Carlo method for the infrared effective monopole action and Katsuya Ishiguro for long term collaboration. He would like to thank  Gerrit Schierholz, Vitaly Bornyakov and Maxim Chernodub in DESY-ITEP-KANAZAWA group continued until 2009. 

% !TEX root = Review_2026.tex
% !TeX spellcheck = en-US

\end{document}